\documentclass[aps,prx,reprint,superscriptaddress,longbibliography,nofootinbib,floatfix]{revtex4-2}

\usepackage[T1]{fontenc}
\usepackage{lmodern}
\usepackage{graphicx}
\usepackage{amsmath,amssymb}
\usepackage{bm}
\usepackage{array}
\usepackage{upgreek}
\usepackage{xcolor}
\usepackage[colorlinks=true,linkcolor=blue!45!black,citecolor=blue!45!black,urlcolor=blue!45!black]{hyperref}
\graphicspath{{figs/}}
\hypersetup{pdftitle={Hot exchange-only spin qubits in silicon at 1.5 kelvin and zero magnetic field},pdfauthor={Vishvendra S. Poonia}}

\newcommand{\kT}{k_B T}
\newcommand{\EST}{E_{ST}}
\newcommand{\ESTorb}{E_{ST}^{\rm orb}}
\newcommand{\Nosc}{N_{\rm osc}}
\newcommand{\Eorb}{E_{\rm orb}}
\newcommand{\Ev}{E_{v}}
\newcommand{\figref}[1]{Fig.~\ref{#1}}
\newcommand{\ueV}{\ensuremath{\upmu\mathrm{eV}}}
\newcommand{\us}{\ensuremath{\upmu\mathrm{s}}}
\newcolumntype{L}[1]{>{\raggedright\arraybackslash}p{#1}}

\begin{document}

\title{Hot exchange-only spin qubits in silicon at 1.5 kelvin and zero magnetic field}

\author{Vishvendra S. Poonia}
\email{vishvendra@ece.iitr.ac.in}
\affiliation{Department of Electronics and Communication Engineering, Indian Institute of Technology Roorkee, Roorkee 247667, India}

\date{December 13, 2026}

\begin{abstract}
Spin qubits in gate-defined silicon quantum dots can be made with industrial semiconductor processes, but they are operated near 0.1~K where a dilution refrigerator removes only about a milliwatt of heat. This small cooling power limits both the number of qubits and the control electronics that can sit next to them. A stage near 1.5~K that is cooled by pumping on liquid helium-4 provides watts of cooling, and by our estimate for present refrigerators it needs more than four orders of magnitude less electrical power per watt of heat removed. Exchange-only qubits suit such a stage well. Each qubit is encoded in the total-spin-1/2 states of three electrons and is controlled solely by baseband voltage pulses that switch the exchange interaction, so it needs neither a magnetic field nor microwaves. At zero magnetic field the logical states of an idle qubit are exactly degenerate, and time-reversal symmetry forbids one-phonon spin flips of the individual electrons. Heat can therefore reach the encoded information only through the charge degrees of freedom that initialize, read out and couple the spins. We analyse such qubits at 1.5~K and zero field, taking the 2026 HRL quantum processing unit as the reference device. We show that every charge excitation energy that protects an operation from thermal error must exceed about 8 to 16~$\kT$, which is 1 to 2~meV at 1.5~K. In present devices the smallest of these energies is the singlet-triplet splitting of only about 0.2~meV in the two-electron dot that initializes and reads out the qubit. Numerically exact two-electron calculations trace this small splitting to Coulomb correlation, which drives the electron pair towards a rotating Wigner molecule whose lowest triplet lies close to the singlet. A small and nearly circular dot with a confinement energy of 4 to 5~meV and an aspect ratio of at most 1.1 raises the splitting to 1.1 to 1.5~meV. We also identify a thermal initialization error that appears when the gate voltages leave the loading window faster than electrons can tunnel, and we derive a closed-form slow-exit law that shows how to suppress it. With these changes and with valley and orbital excitation energies near 2~meV the combined initialization and readout error at 1.5~K stays at its base-temperature value. The main open question is how charge noise grows with temperature. If its power rises linearly with temperature the CNOT error grows by about $10^{-4}$ at 1.5~K, and if it rises quadratically by about $10^{-3}$. With present refrigerators our estimate of the cryogenic wall-plug power for a million qubits falls from about 44~MW to below 0.3~MW. We propose six experiments to test these predictions, five of which can run on existing devices.
\end{abstract}

\maketitle

\section{Introduction}
\label{sec-intro}

A fault-tolerant quantum computer that solves useful problems will need a very large number of physical qubits. At a physical error rate of $10^{-3}$ the surface-code estimate for factoring a 2000-bit integer was about a billion physical qubits~\cite{Fowler2012}, and optimized algorithms have since lowered the count for a 2048-bit RSA integer to about twenty million~\cite{GidneyEkera2021} and then to below one million~\cite{Gidney2025}. Electron spins confined in gate-defined silicon quantum dots are promising candidates for this scale~\cite{LossDiVincenzo1998,Zwanenburg2013,Burkard2023}. Plunger gates about 100~nm in diameter define the dots~\cite{HaW2022}, so a qubit occupies much less than a square micrometre. Quantum-dot devices are made on 300-mm industrial lines~\cite{Zwerver2022,Neyens2024,Steinacker2025} and in a commercial 22-nm fully depleted silicon-on-insulator process~\cite{Thomas2025}, and HRL has moved from CMOS-like processing of its own~\cite{HaW2022} to a 200-mm foundry process~\cite{HRLQPU2026}. The obstacle to scaling is therefore not the size of the qubits but the delivery of their control signals and the removal of the heat that these signals generate~\cite{Vandersypen2017,Franke2019,GonzalezZalba2021,Hornibrook2015}. Present silicon qubit chips are operated near 0.1~K in dilution refrigerators that remove only about 0.5 to 1~mW at that temperature~\cite{HRLQPU2026,Krinner2019}. Control electronics for many qubits dissipate watts and must therefore sit at 4~K~\cite{HRLQPU2026,GonzalezZalba2021}, so every fast control line runs from the 4~K stage down to the 0.1~K stage.

A stage near 1.5~K changes this picture. Pumping on a bath of liquid helium-4 lowers its vapour pressure and cools it to about 1.5~K without helium-3 or a dilution refrigerator~\cite{Pobell2007,Yang2020}, and each of the eight 1.8~K refrigeration units of the Large Hadron Collider provides 2.4~kW of cooling~\cite{Claudet2000}. Heat is also far cheaper to remove at this temperature. By the estimate of Sec.~\ref{sec-model-power} a dilution-refrigerator system draws 40~kW or more of electrical power for each milliwatt that it removes at 0.1~K. A large helium plant needs about 1~kW for each watt removed at 1.8~K~\cite{Parma2014}, and our model gives about 2~kW per watt at 1.5~K. If qubits worked as well at 1.5~K as at 0.1~K, the control electronics could move next to them where orders of magnitude more cooling power is available~\cite{Vandersypen2017,Yang2020,Petit2020}. With present refrigerators the electrical power spent on cooling would also fall by orders of magnitude, as estimated in Sec.~\ref{sec-res-power}.

Several experiments have shown that silicon spin qubits remain operable above 1~K. Yang et~al.\ operated electron spin qubits in silicon metal-oxide-semiconductor (MOS) quantum dots near 1.5~K~\cite{Yang2020}. Petit et~al.\ operated such qubits at 1.1~K and demonstrated universal logic including two-qubit gates~\cite{Petit2020,Petit2022}. Huang et~al.\ operated silicon spin qubits at 1~K with initialization and readout fidelities up to 99.34\% and a controlled-phase gate fidelity of 98.92\%, using an algorithmic initialization that combines parity measurements with two-qubit logic to move entropy between qubits~\cite{Huang2024}. Hole spin qubits in fin field-effect transistors have been operated above 4~K~\cite{Camenzind2022}. Pauli spin blockade readout has been used at and above 1~K~\cite{Petit2020,Yang2020,Huang2024}, and parity readout of a silicon double dot has reached a single-shot fidelity above 99.9\% at 0.5~K~\cite{Niegemann2022}. Charge sensors have been designed for operation above 1~K~\cite{Huang2021}. Single-shot latched readout of the spin parity of two electrons in phosphorus-donor quantum dots has been demonstrated in 175~ns with 99.44\% fidelity at 20~mK and with 97.87\% fidelity in 1.5~\us\ at 3.7~K~\cite{Geng2025}. The experiment closest to our proposal is that of Hamonic et~al.~\cite{Hamonic2025}. They operated a foundry-fabricated singlet-triplet unit cell of two electron spins with controllable exchange, singlet initialization and single-shot in-situ dispersive readout at temperatures up to 1~K.

The qubits of Refs.~\cite{Yang2020,Petit2020,Petit2022,Huang2024,Camenzind2022} store information in the Zeeman-split states of single electron or hole spins in a magnetic field. The unit cell of Ref.~\cite{Hamonic2025} is a singlet-triplet qubit operated in a field of 1~T, and Refs.~\cite{Niegemann2022,Huang2021,Geng2025} demonstrate readout without coherent qubit control. At 1~K the thermal energy of 86~\ueV\ is comparable to the Zeeman energy of 116~\ueV\ of an electron spin with $g\approx2$ in a field of 1~T. The thermal polarization of a single spin is then far from complete, and initialization relies instead on loading a two-electron singlet~\cite{Yang2020,Petit2020} or on measurement and entropy transfer between qubits~\cite{Huang2024}. Singlet loading is protected by the singlet-triplet splitting of the two-electron dot, which is the charge-sector energy that this work identifies as the main obstacle to operation at elevated temperature. Microwave driving also heats the device and shifts the qubit frequencies~\cite{Undseth2023}. Undseth et~al.\ found that baseband pulses cause such shifts as well and that a raised base temperature of 200~mK suppresses them~\cite{Undseth2023}.

Exchange-only qubits take a different route. The concept grew out of decoherence-free subspaces~\cite{Bacon2000,Kempe2001}, and in its three-spin form the qubit is encoded in the two-dimensional subspace of three electron spins with total spin $S=1/2$ and a fixed spin projection~\cite{DiVincenzo2000,Kempe2001,Fong2011,Russ2017}. The logical information then resides in the relative spin configuration of the three electrons and not in the orientation of any single spin. Exchange between neighbouring spins alone provides universal control, and baseband voltage pulses on the gate electrodes switch it on and off. Exchange-only qubits therefore require neither micromagnets nor microwave lines~\cite{DiVincenzo2000,Laird2010,Medford2013NN,Eng2015,Andrews2019,Weinstein2023}, and in isotopically enriched silicon they have been operated at zero or near-zero applied magnetic field~\cite{Eng2015,Andrews2019,Weinstein2023}. Exchange oscillations in a Si/SiGe double dot have also been characterized at zero applied field with the field gradient of residual nuclear spins in place of a micromagnet~\cite{Stemp2026}. HRL Laboratories has developed this approach into an integrated processor. Its 2026 quantum processing unit (QPU) combines a 54-dot Si/SiGe chip that hosts up to 18 qubits with a cryogenic CMOS controller at 4~K that generates all fast control signals, and a superconducting ribbon cable with 296 lines carries these signals to the qubit chip~\cite{HRLQPU2026}. Its mean single-qubit and CNOT errors are about $2\times10^{-4}$ and $3\times10^{-3}$, and it executes repetition codes autonomously~\cite{HRLQPU2026}. Related work has demonstrated coherent control of a triangular exchange-only qubit~\cite{Acuna2024}, always-on~\cite{Broz2026AEON} and leakage-protected~\cite{Broz2026LPI} operation of such triangular qubits and full-permutation dynamical decoupling~\cite{Sun2024}. Exchange-only control has also been benchmarked across the total-spin-zero manifold of arrays of up to 48 spins with an effective system-level error of about $3\times10^{-4}$ per exchange~\cite{HRLMS2026}, and exchange-only operation is being developed on industrially fabricated silicon devices~\cite{Heinz2025,Madzik2025}.

The HRL QPU runs with an electron temperature of 150~mK, and its authors point to a low temperature as a condition for high-fidelity initialization and readout~\cite{HRLQPU2026}. We ask whether this condition is fundamental. At zero magnetic field the two logical states of an idle exchange-only qubit are exactly degenerate, so the stored information carries no energy splitting that heat could relax. Each electron is moreover a Kramers doublet, and at zero field time-reversal symmetry forbids one-phonon transitions between its two spin states~\cite{Khaetskii2001,Golovach2004}. Heat can therefore act on the encoded information only indirectly through the charge degrees of freedom that initialize, read out and couple the spins. Their excitation energies are set by the electrostatic design and by the heterostructure, and engineering can raise them. Charge-mediated thermal processes may already matter near 0.2~K. HRL's 2022 study of state preparation and measurement (SPAM) found a SPAM error of $2.5\times10^{-3}$ at an electron temperature of about 220~mK. Identified mechanisms accounted for about 60\% of this error, and thermally excited states of the third electron were suggested as the origin of the remainder~\cite{Blumoff2022}.

In this work we propose exchange-only qubits operated at 1.5~K and zero magnetic field, and we follow the problem from the electronic structure of a single quantum dot to the electrical power of the cryogenic plant. Every model is parametrized with values measured by HRL and by other groups. For each operation we identify the first process to fail as the temperature rises, quantify the error that it causes and find the device change that restores the base-temperature performance. Our main results are the following.
\begin{enumerate}
\item At zero magnetic field the spin sector of an exchange-only qubit is thermally inert to a very good approximation, and every thermally activated error mechanism resides in the charge sector (Sec.~\ref{sec-where}).
\item These mechanisms obey a common thermal-margin rule. Every charge excitation energy that separates a correct state from an erroneous one must exceed $\kT\ln(gN/\epsilon)$. Here $g$ is the degeneracy of the erroneous state, $N$ is the number of independent opportunities for thermal excitation per operation and $\epsilon$ is the target error. In practice this means 8 to 16~$\kT$. A qubit at elevated temperature thus behaves like a cold qubit whose charge excitation energies have been scaled up in proportion to the temperature (Sec.~\ref{sec-rule}).
\item We compute the singlet-triplet splitting of two electrons in a Si/SiGe quantum dot with a numerically exact method that includes the finite thickness of the quantum well, screening by a nearby gate and the anisotropy of the confinement potential. Coulomb correlation accounts for the splitting of about 0.2~meV in present devices. A small and nearly circular dot with a confinement energy of 4 to 5~meV and an aspect ratio of at most 1.1 raises the splitting to 1.1 to 1.5~meV, provided that its valley splitting exceeds about 1.6 times the target splitting. An electrostatic bound shows that a single plunger gate of matched size above a shallow quantum well can provide this confinement (Sec.~\ref{sec-res-gap}).
\item Singlet initialization by tunnelling from a reservoir contains a thermal error term proportional to $e^{-\delta w/\kT}$, where $\delta w$ is the energy separation between the reservoir electrochemical potential at the loading point and the singlet transition energy. This term appears when the gate voltages leave the loading window faster than electrons can tunnel. We derive the closed-form law $\epsilon=\epsilon_{\rm eq}/(1-v/\Gamma\kT)$ for slow exits, which shows how the term is suppressed (Sec.~\ref{sec-res-prep}).
\item The spin-to-charge contrast of Pauli spin blockade readout decreases as $\tanh(\EST/4\kT)$ and the signal of the charge sensor decreases as $\tanh(\delta\mu/4\kT)$, where $\delta\mu$ is the shift of the sensor level induced by the readout charge. With an increased singlet-triplet splitting and a more strongly coupled sensor the readout error at 1.5~K equals that at 150~mK (Sec.~\ref{sec-res-readout}).
\item Thermal population of excited valley and orbital states adds a gate error that remains below $10^{-4}$ per CNOT when the lowest such excitation energy exceeds 12 to 13~$\kT$. The temperature dependence of charge noise is the main unknown, and we bracket its effect between two temperature exponents suggested by measurements (Sec.~\ref{sec-res-gates}).
\item Combining these results we specify a 1.5~K module and evaluate its error contributions and its cryogenic power. With present dilution refrigerators the cryogenic power falls by a factor between about 15 and more than 1000, depending on the heat load that each qubit places on the coldest stage. This saving rests on the low efficiency of present dilution refrigerators. At 15\% of the Carnot efficiency the saving per watt of heat would be only a factor of 10 to 15, and the cooling capacity and wiring of the cold stage would become the main arguments for operation at 1.5~K (Secs.~\ref{sec-res-budget} to \ref{sec-module}).
\item We propose six experiments that test these predictions, five of them on existing hardware (Sec.~\ref{sec-tests}).
\end{enumerate}

Several parts of this problem have been studied before, and the present analysis builds on that work. Brooks, Lundgren and Tahan computed phonon-induced errors of exchange gates in a Si/SiGe singlet-triplet double dot and found that above about 0.3~K the dominant contribution moves from phonon effects on the two-electron spin states to phonon coupling with an excited orbital state~\cite{Brooks2024}. Mehl and DiVincenzo analysed triple-dot qubits coupled to a thermal bath within a Davies master equation~\cite{MehlDiVincenzo2013}. Phonon-mediated relaxation and dephasing of singlet-triplet qubits were studied by Hu~\cite{Hu2011} and by Kornich et~al.~\cite{Kornich2014,Kornich2018}. Strong Coulomb correlation was studied with configuration-interaction methods in two-electron Si/SiGe dots by Ercan et~al.~\cite{Ercan2021,Ercan2022}, in anisotropic silicon hole dots by Abadillo-Uriel et~al.~\cite{AbadilloUriel2021} and in silicon double dots by Yannouleas and Landman~\cite{Yannouleas2022}. HRL reports that the two-electron splittings of its current devices are consistent with configuration-interaction simulations of orbital-limited excitations~\cite{HRLQPU2026}, as spin-blockade spectroscopy had first indicated for one Si/SiGe device~\cite{Jones2019}. Its valley splittings exceed 1~meV~\cite{HRLQPU2026}. The energy consumption of quantum computers was analysed at the system level by Fellous-Asiani et~al.\ and by Martin et~al.~\cite{FellousAsiani2023,Martin2022}, and Santos et~al.\ estimated the energy cost of fault-tolerant computation with silicon spin qubits held near 1~K~\cite{Santos2026}. Steinacker et~al.\ benchmarked two-qubit silicon devices at several temperatures by gate set tomography and combined the measured errors with a model of cooling power and error-correction overhead~\cite{Steinacker2026}. They found a finite optimal operating temperature that is shaped by a crossover near 1~K, above which the gate fidelity of their devices degrades rapidly, and they placed the optimum between about 0.5 and 1.5~K for qubits of comparable performance. To our knowledge no study of exchange-only qubits at elevated temperature has yet connected each device excitation energy to an error mechanism and each error mechanism to the power of the full cryogenic system.

The paper is organized as follows. Section~\ref{sec-where} identifies the degrees of freedom through which heat acts and formulates the thermal-margin rule. Section~\ref{sec-models} describes the models and the reference values. Section~\ref{sec-results} presents the results for the two-electron splitting and for the individual operations of the qubit. It then combines the errors and evaluates the cryogenic power. Section~\ref{sec-module} translates these results into a design for a 1.5~K module. Section~\ref{sec-tests} proposes experiments on existing hardware, and Secs.~\ref{sec-discussion} and \ref{sec-conclusion} discuss the limitations of this work and conclude. The Supplemental Material (SM) at the end of this document contains derivations, numerical checks and the model parameters.
\section{Thermal processes in exchange-only qubits}
\label{sec-where}

\begin{figure*}[t]
\centering
\includegraphics[width=\textwidth]{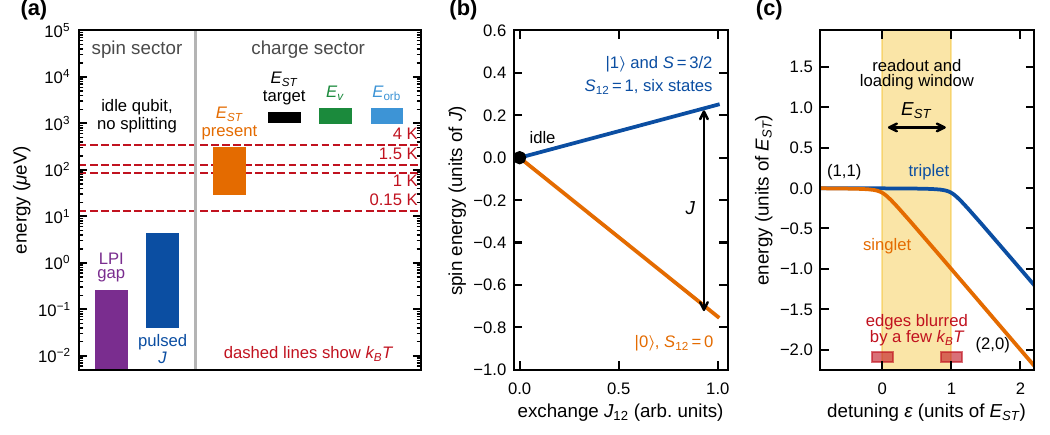}
\caption{Energy scales of an exchange-only qubit. (a) Excitation energies of the spin sector (left) and of the charge sector (right) compared with the thermal energy $\kT$ (dashed lines) at 0.15, 1, 1.5 and 4~K. The bars on the left show the gap $E_g$ of the leakage-protected idle (LPI) point for $E_g/h$ between 1 and 60~MHz~\cite{Broz2026LPI} and the exchange energy $J$ during pulses for $J/h$ between 10~MHz and 1~GHz. The bars on the right show the two-electron singlet-triplet splitting $\EST$ of present devices and the splitting targeted in this work, together with the valley and orbital excitation energies reported for HRL devices~\cite{HRLQPU2026}. The two logical states of an idle qubit are degenerate. (b) Spin energies of three spins as a function of $J_{12}$ with $J_{23}=0$. The six states with $S_{12}=1$ comprise the $|1\rangle$ doublet and the $S=3/2$ quadruplet and have energy $J_{12}/4$. The two states with $S_{12}=0$ form the $|0\rangle$ doublet and have energy $-3J_{12}/4$. At the idle point all eight states are degenerate. (c) Charge states of a two-electron double dot as a function of the interdot detuning $\varepsilon$. The singlet enters the doubly occupied charge state at $\varepsilon=0$, whereas the triplet enters it only at $\varepsilon=\EST$. The detuning window between these two transitions is used for loading and for readout, and its edges are thermally broadened over a few $\kT$.}
\label{fig-concept}
\end{figure*}

\subsection{Thermal occupation of excited states}

In thermal equilibrium at temperature $T$, a state with degeneracy $g$ that lies at an excitation energy $\Delta E$ above the intended state of a qubit operation is occupied with probability $g e^{-\Delta E/\kT}/(1+g e^{-\Delta E/\kT})$. This probability reduces to $g e^{-\Delta E/\kT}$ when it is small. Here the intended state is the state that an operation is designed to produce, for example the singlet ground state of a two-electron dot after initialization. The excitation energy $\Delta E$ is the energy difference between the intended state and the lowest state whose occupation would constitute an error, for example the lowest two-electron triplet state. Temperature thus enters the error of each operation through the dimensionless ratios $\Delta E/\kT$ of the relevant excitation energies. It also enters through the temperature dependence of noise sources such as charge fluctuators, which we treat separately. The thermal energy $\kT$ equals 12.9~\ueV\ at 150~mK, 86~\ueV\ at 1~K, 129~\ueV\ at 1.5~K and 362~\ueV\ at 4.2~K. A typical singlet-triplet splitting in present devices is 0.2~meV. For this excitation energy the Boltzmann factor $e^{-\Delta E/\kT}$ is $1.9\times10^{-7}$ at 150~mK but 0.21 at 1.5~K. A device can operate with negligible thermal error at one temperature and fail at a temperature only ten times higher. Figure~\ref{fig-concept}(a) compares the excitation energies of an exchange-only qubit with $\kT$. These energies fall into two classes with very different thermal behaviour, which we discuss in turn.

\subsection{The spin sector at zero magnetic field}
\label{sec-spin}

An exchange-only qubit consists of three electron spins $\mathbf{S}_1$, $\mathbf{S}_2$ and $\mathbf{S}_3$ in three neighbouring quantum dots. In a linear array the spins are coupled by the Heisenberg exchange Hamiltonian
\begin{equation}
H_{\rm ex}=J_{12}\,\mathbf{S}_1\cdot\mathbf{S}_2+J_{23}\,\mathbf{S}_2\cdot\mathbf{S}_3 ,
\label{eq-hex}
\end{equation}
and a triangular array contains an additional term $J_{13}\,\mathbf{S}_1\cdot\mathbf{S}_3$. The eight spin states decompose into a quadruplet with total spin $S=3/2$ and two doublets with $S=1/2$. The qubit is encoded in the two doublets. In the logical state $|0\rangle$ spins 1 and 2 form a singlet ($S_{12}=0$), and in $|1\rangle$ they form a triplet ($S_{12}=1$) that is coupled with spin 3 to a total spin of 1/2. The total spin projection $m=\pm1/2$ is a gauge degree of freedom that carries no logical information~\cite{DiVincenzo2000,Kempe2001,Russ2017}. Pulses of $J_{12}$ and $J_{23}$ rotate the qubit about two axes separated by 120 degrees~\cite{DiVincenzo2000}, and sequences of such pulses generate arbitrary single-qubit gates. Two-qubit gates use exchange between dots of neighbouring qubits~\cite{DiVincenzo2000,Fong2011,Weinstein2023}.

Figure~\ref{fig-concept}(b) shows the spin energies as a function of $J_{12}$. At the idle point all exchange couplings are switched off and the eight spin states are degenerate. During a pulse the logical states are split by the exchange energy $J$. Even for $J/h=1$~GHz this splitting is only 4.1~\ueV, which is about 5\% of $\kT$ at 1~K.

A thermal environment can change the state of the qubit only if two conditions are fulfilled. The environment must be able to exchange energy with the qubit at the frequencies of its transitions, and there must be a coupling operator with non-zero matrix elements between the logical states. To examine both conditions we write the low-energy Hamiltonian of the three electrons at zero magnetic field as
\begin{equation*}
H=H_c(Q)+\sum_{i<j}J_{ij}(Q)\,\mathbf{S}_i\cdot\mathbf{S}_j+H_{\rm hf}+H_{\rm so}.
\end{equation*}
Here $Q$ denotes the charge coordinates of the device, namely the positions of the electrons and their orbital and valley states. It also includes the occupations of the reservoirs and of the sensor dot as well as the charge states of defects in the gate stack and the heterostructure. The term $H_c(Q)$ contains the confinement potential, the Coulomb interaction and the coupling of these charge coordinates to phonons and to charge fluctuators. It does not act on the spins. The second term is the exchange interaction, whose strength depends on the charge coordinates through the tunnel coupling and the detuning of neighbouring dots. The term $H_{\rm hf}$ describes the hyperfine coupling to the $^{29}$Si and $^{73}$Ge nuclear spins, and $H_{\rm so}$ describes the weak spin-orbit coupling in silicon.

The exchange term commutes with the total spin $\mathbf{S}^2$ and with its projection $S_z$, because each product $\mathbf{S}_i\cdot\mathbf{S}_j$ is invariant under global spin rotations. Consequently, a process that acts on the spins only through the exchange energies $J_{ij}(Q)$ can neither induce leakage from the $S=1/2$ subspace into the quadruplet nor act on the gauge $m$. Its only effect on the qubit is a rotation within the logical subspace by an angle set by the time integral of the exchange energies. Thermal fluctuations of the charge coordinates thus enter the qubit as fluctuations $\delta J_{ij}$ of the exchange energies, which appear as gate errors during exchange pulses and as dephasing when exchange is kept on. At the idle point the residual exchange is close to zero, and fluctuations of $Q$ then have a correspondingly small effect.

The spin-dependent terms that do not depend on the charge coordinates behave differently. A single electron at zero magnetic field is a Kramers doublet. A perturbation that preserves time-reversal symmetry such as a lattice vibration or an electric field has no matrix element between the two Kramers partners. Khaetskii and Nazarov showed that the one-phonon spin-flip matrix element is proportional to the Zeeman energy~\cite{Khaetskii2001}. Golovach et~al.\ showed that to first order in the spin-orbit coupling the effective fluctuating magnetic field produced by phonons has the form $\mathbf{B}\times\bm{\Omega}(t)$ with $\bm{\Omega}(t)$ linear in the phonon field~\cite{Golovach2004}, so this field vanishes at zero magnetic field. San-Jose et~al.\ showed that a spin can nevertheless dephase at zero field through a geometric mechanism~\cite{SanJose2006}. This mechanism is of second order in the fluctuating electric field and requires fluctuations along two independent spatial directions. In GaAs dots below about 0.1~K it is driven mainly by Ohmic charge fluctuations from electron-hole excitations in nearby gates and point contacts and not by phonons, with a possible contribution of $1/f$ noise. Its rate rises roughly as $T^5$ for Ohmic noise and as $T^9$ for phonons and falls as the fourth power of the spin-orbit length~\cite{SanJose2006}. Rashba coefficients of order $10^{-12}$~eV\,cm measured in Si/SiGe quantum wells~\cite{Wilamowski2002} correspond to spin-orbit lengths of several tens of micrometres. Scaling the GaAs estimate of Ref.~\cite{SanJose2006} to 1.5~K with the Ohmic power law gives a dephasing time of about 10~ms for a spin-orbit length of 10~\textmu m and about 0.2~s for 20~\textmu m, as detailed in SM Sec.~\ref{sm-phonons}. Both times are far longer than the hyperfine-limited dephasing time discussed below. We include the mechanism in the charge noise because its magnitude is set by fluctuations of the charge coordinates. The hyperfine fields determine the dephasing time $T_2^*$ of an idle qubit and cause leakage through field gradients~\cite{HRLQPU2026,Kerckhoff2021,Sun2024}. At zero magnetic field the nuclear Zeeman energies vanish and the nuclear spin bath is in its infinite-temperature state at all temperatures considered here. The statistics of the hyperfine fields thus do not depend on the temperature of the device. A possible exception is the $^{73}$Ge bath, whose quadrupolar splitting arises from static electric-field gradients in the SiGe alloy and whose noise spectrum is shaped by the exchange pulses themselves~\cite{Kerckhoff2021}. A coupling of these nuclei to fluctuating electric fields could add a temperature dependence through charge noise, but Ref.~\cite{Kerckhoff2021} did not observe such a coupling and it remains speculative.

Phonons and charge fluctuations do act on states that are split by exchange, but they do so by modulating the charge distribution of the electrons. The singlet and triplet states of a pair of electrons have different admixtures of doubly occupied charge configurations, and phonons and electric fields couple to this difference~\cite{Hu2011,Kornich2014,Kornich2018,Brooks2024,MehlDiVincenzo2013}. In the Hamiltonian above these processes are contained in the dependence of $J_{ij}$ on $Q$, and we treat them through the measured fluctuations of exchange (Sec.~\ref{sec-res-gates}).

We conclude that to a very good approximation thermal excitations act on an exchange-only qubit at zero magnetic field only through its charge degrees of freedom. The environment couples to the encoded information either through the exchange energies $J_{ij}(Q)$ that preserve the total spin or through spin-orbit terms whose effect is controlled by the motion of the charges. The magnetic couplings that do not depend on the charge coordinates are the hyperfine fields, and their statistics are essentially independent of temperature in the relevant range. This implies that the thermal robustness of an exchange-only qubit is determined by the excitation energies and the fluctuation spectra of its charge degrees of freedom, and that both can be improved by electrostatic and heterostructure engineering without any change to the spin encoding. For single-spin qubits the situation is different. Their information is stored in the Zeeman splitting $g\mu_BB$, and the thermal occupation $e^{-g\mu_BB/\kT}$ of the excited Zeeman state limits initialization by thermalization or by energy-selective tunnelling. Experiments near and above 1~K have instead loaded a two-electron singlet and separated it adiabatically, which relies on the singlet-triplet splitting instead of the Zeeman energy~\cite{Yang2020,Petit2020}. Others have used measurement and entropy transfer between qubits~\cite{Huang2024}.

\subsection{The charge sector}
\label{sec-charge}

We refer to the charge coordinates $Q$ and their excitations as the charge sector of the device. The charge sector comprises the charge configuration of the dots, given by the number of electrons in each dot. It further comprises the orbital and valley states of each electron, the occupations of the reservoirs and of the sensor dot as well as the charge states of defects near the quantum well. Its excitation energies are electrostatic and quantum-confinement energies. They are charging energies and interdot detunings, orbital excitation energies and valley splittings as well as Coulomb correlation energies. The singlet-triplet splittings, valley splittings and orbital energies measured in Si/SiGe dots range from about 20~\ueV\ to about 2~meV~\cite{Jones2019,Dodson2022,HRLQPU2026}. Many of these energies are thus comparable to $\kT$ between 1 and 4~K.

Although the qubit is encoded in spins, every operation other than an exchange rotation relies on a conversion between spin and charge that is controlled by charge-sector energies. The connection is provided by the Pauli exclusion principle, which ties the spin symmetry of two electrons to the symmetry of their orbital wave function. Two electrons in the same dot can both occupy the lowest orbital and valley state only in the spin singlet. A spin triplet requires one electron in an excited orbital or valley state, and the associated cost is the singlet-triplet splitting $\EST$. Although $\EST$ labels spin states, it is determined by the orbital and valley spectrum of the dot and by Coulomb correlation and is thus a charge-sector energy. The same holds for the other energies that protect the qubit operations.

The operations of an exchange-only processor depend on the charge sector as follows. For initialization a dot is loaded with two electrons in the singlet state by tunnelling from a reservoir, and the triplet is admitted with a probability of about $3e^{-\EST/\kT}$. For readout the two spins of a pair are moved towards one dot by increasing the detuning. The singlet can enter the doubly occupied charge state, whereas the triplet is blocked by the Pauli principle until the detuning exceeds $\EST$~\cite{Ono2002,Petta2005}. The detuning window of width $\EST$ between these two transitions [\figref{fig-concept}(c)] converts the spin state into a charge state, and the thermal broadening of its edges over a few $\kT$ reduces the contrast when $\EST$ is not much larger than $\kT$. A charge sensor converts the charge state into a current, and its Coulomb peak is likewise broadened by $\kT$. During gates the exchange pulses shift the electron wave functions towards neighbouring dots. If a dot has a low-lying valley or orbital excitation, thermal population of that state changes the exchange energy and produces a gate error. Charge fluctuators in the gate stack and near the semiconductor surface shift the dot potentials and thereby the exchange energies, and the charge noise that they produce increases with temperature~\cite{Petit2018,Connors2019}. Finally, electrons can tunnel between the dots and the reservoirs when the corresponding transition energies lie within a few $\kT$ of the reservoir electrochemical potential.

Figure~\ref{fig-concept}(a) shows that the spin-sector energies lie far below $\kT$ even at 150~mK so that thermal excitations have no direct effect on them. The charge-sector energies of HRL's devices instead lie well above $\kT$ at 150~mK. The valley and orbital excitation energies of 1 to 2~meV remain above $\kT$ even at 4~K~\cite{HRLQPU2026}. The singlet-triplet splitting is different. Measured values in Si/SiGe dots range from a few tens to a few hundred \ueV~\cite{Jones2019,Dodson2022,HRLQPU2026}. HRL infers a median two-electron excited-state splitting of about 200~\ueV\ from the widths of the initialization windows of nine 54-dot devices~\cite{HRLQPU2026}. A splitting of 200~\ueV\ corresponds to only about $1.5\,\kT$ at 1.5~K, far below the 8 to 16~$\kT$ required by the thermal-margin rule of Sec.~\ref{sec-rule}. The singlet-triplet splitting of the initialization and readout dot is thus the first limitation to operation at elevated temperature.

\subsection{A thermal-margin rule}
\label{sec-rule}

All thermally activated processes described above share a common structure. An erroneous state of degeneracy $g$ lies at an excitation energy $E$ above the correct state, and an operation provides $N$ independent opportunities for thermal excitation into it. The error probability per operation is then approximately $Ng\,e^{-E/\kT}$, and the requirement that it does not exceed a target $\epsilon$ yields
\begin{equation}
E \ \geq\ a\,\kT\,\ln\!\frac{gN}{\epsilon}.
\label{eq-rule}
\end{equation}
The factor $a$ equals 1 when the full excitation energy protects the correct state. It equals 2 for Pauli spin blockade readout, because the readout point lies at the centre of the detuning window and each spin branch is protected by only half of the singlet-triplet splitting. Table~\ref{tab-margin} lists $g$, $N$ and $\epsilon$ for each function of the qubit together with the resulting requirements. All requirements lie between about 8 and 16~$\kT$, which corresponds to 1 to 2~meV at 1.5~K. The only exception is the level shift $\delta\mu$ of the charge sensor. It is a signal amplitude and not a protecting excitation energy, and 4 to 6~$\kT$ is sufficient for it.

Equation~\eqref{eq-rule} has two consequences that guide the rest of this work. First, the error target enters only logarithmically. A reduction of the target from $10^{-4}$ to $10^{-6}$ increases the required energy by only $\ln100\approx4.6\,\kT$. Second, every requirement is a fixed multiple of $\kT$. If all charge excitation energies of a device that operates at a temperature $T_0$ are multiplied by $T/T_0$, every Boltzmann factor remains unchanged and the device operates equally well at $T$ as far as thermally activated errors are concerned. To first order an exchange-only qubit that operates at elevated temperature is a cold qubit whose charge excitation energies have been scaled up in proportion to the temperature. A change from 150~mK to 1.5~K requires a tenfold increase of these energies. The valley and orbital excitation energies of HRL's devices already approach this requirement and the larger measured values meet it~\cite{HRLQPU2026}. In contrast the singlet-triplet splitting falls short by a factor of five to seven. Section~\ref{sec-res-gap} shows how this deficit can be removed.

The scaling argument applies only to errors that are determined by Boltzmann factors of fixed excitation energies, and three classes of error mechanisms do not follow it. First, charge noise arises from an ensemble of two-level fluctuators with a broad distribution of activation energies. Its spectral density therefore increases with temperature as a power law and cannot be suppressed by increasing any single excitation energy of the qubit (Sec.~\ref{sec-res-gates}). Second, the signal-to-noise ratio of charge sensing is limited by amplifier noise and shot noise whose magnitudes do not depend on the excitation energies of the qubit (Sec.~\ref{sec-res-readout}). Third, the initialization error depends on the ratio of the ramp speed of the gate voltages to the product of the tunnelling rate and $\kT$. This ratio is a kinetic and not an equilibrium quantity (Sec.~\ref{sec-res-prep}). In addition, the cryogenic power depends on temperature through the efficiency of the refrigerator and not through any property of the qubit (Sec.~\ref{sec-res-power}). These mechanisms are treated separately in Sec.~\ref{sec-results}.

\begin{table*}[t]
\caption{The thermal-margin rule of Eq.~\eqref{eq-rule} applied to each function of an exchange-only qubit. Here $g$ is the degeneracy of the erroneous state, $N$ is the number of opportunities for thermal excitation per operation and $\epsilon$ is the target error. The last three columns give the required energy at 0.15, 1 and 1.5~K. Heralding refers to one additional measurement with assignment error $10^{-3}$. The dot-heating row assumes the 37 exchange pulses of HRL's CNOT gate~\cite{HRLQPU2026}, two electrons per pulse and a probability $\eta=0.3$ that an excited electron causes an error in its pulse. The sensor row corresponds to a signal of 76 to 90\% of its maximum value.}
\label{tab-margin}
\begin{ruledtabular}
\begin{tabular}{lllcccc}
Function & Energy & $g$, $N$, target & $E/\kT$ & 0.15 K (meV) & 1 K (meV) & 1.5 K (meV) \\
\hline
Initialization, equilibrium & $\EST$ & 3, 1, $10^{-4}$ ($10^{-6}$) & 10.3 (14.9) & 0.13 (0.19) & 0.89 (1.29) & 1.33 (1.93) \\
Initialization, heralded & $\EST$ & 3, 1, $10^{-6}$ after heralding & 8.0 & 0.10 & 0.69 & 1.04 \\
Readout contrast $\ge0.96$ & $\EST$ & $a=2$ & 7.8 & 0.10 & 0.67 & 1.01 \\
Sensor signal & $\delta\mu$ & signal amplitude & 4 to 6 & 0.05 to 0.08 & 0.34 to 0.52 & 0.52 to 0.78 \\
Dot heating per CNOT & $\Ev$, $\Eorb$ & 1 to 3, 22, $10^{-4}$ & 12.3 to 13.4 & 0.16 to 0.17 & 1.06 to 1.16 & 1.59 to 1.73 \\
Reservoir exchange & margin & 1, 1, $2\times10^{-7}$ & 15.5 & 0.20 & 1.33 & 2.00 \\
\end{tabular}
\end{ruledtabular}
\end{table*}
\section{Models and reference values}
\label{sec-models}

\begin{table}[!tb]
\caption{Reference values used in this work. All values refer to the HRL quantum processing unit of Ref.~\cite{HRLQPU2026} unless another reference is given.}
\label{tab-reference}
\begin{ruledtabular}
\begin{tabular}{L{4.5cm}L{3.7cm}}
Quantity & Value \\
\hline
Electron temperature of the qubit chip & 150 mK \\
Two-electron singlet-triplet splitting $\EST$ from the widths of initialization windows, median over nine 54-dot devices & about 200 \ueV \\
Valley splitting $\Ev$ & above 1 meV (1.04 and 1.81 meV by pulsed spectroscopy, about 2 meV from Hall bars) \\
Single-electron orbital excitation energy $\Eorb$ & about 1 to 2 meV \\
Exchange quality factor $\Nosc$, median and quartiles & 674 (394 and 977) \\
Dephasing time $T_2^*$ of an idle qubit, median & 19.3 \us \\
Mean single-qubit gate error (4 pulses) & $2\times10^{-4}$ \\
Mean CNOT error (37 pulses) & $3\times10^{-3}$ \\
SPAM error with 0.98 \us\ integration in a 2022 six-dot device at an electron temperature of about 220 mK~\cite{Blumoff2022} & $2.5\times10^{-3}$ \\
SPAM error assumed in the noise models of the repetition-code experiments, Supplementary Information of arXiv:2604.16216, Secs.~S8~B and S8~C & 1.1 to $1.2\times10^{-3}$ \\
Controller & CMOS at 4 K, at most 3.5 W \\
Ribbon cable & 296 lines, about 10 \textmu W from 4 K to 50 mK \\
Total heat load on the qubit chip & below 20 \textmu W \\
Dilution refrigerator cooling power & 1 mW at 100 mK \\
\end{tabular}
\end{ruledtabular}
\end{table}

Table~\ref{tab-reference} summarizes the measured values on which the models of this work are based. In this section we describe each model and state its key equations. Derivations, numerical checks and parameters are given in the SM. Each model is minimal and isolates the temperature dependence of a single error mechanism. It is parametrized by measured device values.

\subsection{Two electrons in one dot}
\label{sec-model-gap}

The two-electron singlet-triplet splitting $\EST$ determines the errors of both initialization and readout, and we compute it without perturbative approximations. We model the dot as a two-dimensional harmonic potential with confinement energies $\hbar\omega_x$ and $\hbar\omega_y$. We define the mean confinement energy $\hbar\bar\omega=\sqrt{\hbar\omega_x\hbar\omega_y}$ and the aspect ratio $\omega_y/\omega_x\ge1$, so that a circular dot has an aspect ratio of 1. The Hamiltonian of two electrons is
\begin{equation}
H=\sum_{i=1,2}\left[\frac{\mathbf{p}_i^2}{2m^*}+\frac{m^*}{2}\left(\omega_x^2x_i^2+\omega_y^2y_i^2\right)\right]+V(|\mathbf{r}_1-\mathbf{r}_2|),
\label{eq-h2}
\end{equation}
where $m^*=0.19\,m_0$ is the in-plane effective mass of silicon and $V$ is the Coulomb interaction screened by the dielectric constant $\epsilon_r=11.7$. In a harmonic potential the centre-of-mass motion separates exactly from the relative motion~\cite{Taut1993,Wagner1992,Taut1994}. The centre-of-mass state is identical for the singlet and the triplet, so the splitting is determined by the relative coordinate $\mathbf{r}=\mathbf{r}_1-\mathbf{r}_2$ alone. Because the total wave function is antisymmetric under particle exchange, the orbital part of the singlet is even under $\mathbf{r}\to-\mathbf{r}$ and that of the triplet is odd.

For a circular dot the relative angular momentum $m$ is conserved. The singlet has even $m$ and the triplet odd $m$, and the orbital singlet-triplet splitting $\ESTorb$ is the energy difference between the lowest states with $m=1$ and $m=0$. We introduce the oscillator length $\ell_0=\sqrt{\hbar/m^*\omega}$ and the dimensionless radius $\rho=r/(\sqrt2\,\ell_0)$. The radial equation then reads
\begin{equation}
\left[-\frac12\left(\frac{d^2}{d\rho^2}+\frac1\rho\frac{d}{d\rho}-\frac{m^2}{\rho^2}\right)+\frac{\rho^2}{2}+\frac{\lambda}{\sqrt2\,\rho}\right]u=\varepsilon\,u ,
\label{eq-radial}
\end{equation}
where the energy $\varepsilon$ of the relative motion is measured in units of $\hbar\omega$. The equation contains a single parameter,
\begin{equation}
\lambda=\frac{\ell_0}{a_B^*}=6.15\left(\frac{1~{\rm meV}}{\hbar\omega}\right)^{1/2},
\label{eq-lambda}
\end{equation}
which is the ratio of the oscillator length to the effective Bohr radius $a_B^*=\epsilon_r\hbar^2/(m^*e^2)$ in Gaussian units. In silicon $a_B^*=3.26$~nm. Even a dot with $\hbar\omega=5$~meV has $\lambda=2.7$, so the Coulomb interaction is never a small correction in silicon quantum dots. The two limits of Eq.~\eqref{eq-radial} are
\begin{equation}
\frac{\ESTorb}{\hbar\omega}\simeq
\begin{cases}
1-\sqrt{\pi/8}\,\lambda , & \lambda\ll1,\\[2pt]
\tfrac12\,(\lambda/\sqrt2)^{-2/3}, & \lambda\gg1.
\end{cases}.
\label{eq-limits}
\end{equation}
The first expression follows from first-order perturbation theory in the Coulomb interaction. The second describes two electrons that are localized at a fixed separation on opposite sides of the dot and rotate as a rigid body, which constitutes a two-electron Wigner molecule~\cite{Yannouleas2007,Ellenberger2006,Corrigan2021}.

Electrons in a quantum well are not point charges in a plane. The finite thickness of the well softens the Coulomb interaction at short distances, and a metal gate at a distance $d$ screens it at long distances through image charges. We include both effects by replacing $\lambda/(\sqrt2\rho)$ in Eq.~\eqref{eq-radial} with
\begin{equation}
V(\rho)=\frac{\lambda}{\sqrt2}\left[\frac{1}{\sqrt{\rho^2+\zeta_r^2}}-\frac{1}{\sqrt{\rho^2+D_r^2}}\right],
\label{eq-vsoft}
\end{equation}
where $\zeta_r$ corresponds to an effective well thickness of 1.5~nm and $D_r$ to the distance $2d$ between an electron and the image of the other electron, both in units of $\sqrt2\,\ell_0$. We solve Eq.~\eqref{eq-radial} on a grid of 6000 points and verify the solver against two exact solutions that the radial equation admits at special values of $\lambda$~\cite{Taut1993,Taut1994}. For anisotropic dots we solve the relative motion on a two-dimensional grid, in which the singlet is even and the triplet is odd along the axis of weaker confinement. The two solvers agree to within 0.02\% for circular dots (SM Sec.~\ref{sm-gap}).

A conduction electron in silicon also carries a valley degree of freedom, and the interface of a Si/SiGe quantum well splits the two low-lying valleys by the valley splitting $\Ev$~\cite{Friesen2007}. If $\Ev$ is smaller than the orbital singlet-triplet splitting, the lowest triplet is a valley excitation. Configuration-interaction calculations place it close to $\Ev$ when valley-orbit coupling is weak~\cite{Ercan2021,Ercan2022}. Dodson et~al.\ found the measured singlet-triplet splitting of such dots reduced well below $\Ev$ by electron-electron interactions over their whole range of parameters, and the example values that they report give a ratio of about 0.63~\cite{Dodson2022}. An interface step can reduce it much further~\cite{Ercan2021,Ercan2022}. The relevant two-electron splitting is therefore bounded by
\begin{equation}
\EST\lesssim\min\!\left(\Ev,\ \ESTorb\right).
\label{eq-cap}
\end{equation}
HRL finds the two-electron splittings of its devices consistent with orbital-limited excitations, and its valley splittings exceed 1~meV~\cite{HRLQPU2026}. We therefore focus on $\ESTorb$ and return to the valley splitting that a seed dot requires in Sec.~\ref{sec-res-gap}.

\subsection{Initialization}
\label{sec-model-prep}

A singlet is initialized by allowing a two-electron dot to exchange electrons with a reservoir. We describe this process with the populations of the singlet S, the triplet T and the doublet D. The doublet differs from S and T by one electron. Electrons tunnel into and out of the dot with a rate $\Gamma$ per final state, weighted by the Fermi function of the reservoir (SM Sec.~\ref{sm-prep}). Within the loading window the reservoir electrochemical potential lies between the singlet and the triplet transition energies. A triplet is then converted into the doublet and the doublet decays into the singlet, which is stable. In equilibrium the probability of the erroneous triplet state is
\begin{equation}
\epsilon_{\rm eq}=\frac{g_Te^{-\EST/\kT}}{1+g_Te^{-\EST/\kT}},
\label{eq-eq}
\end{equation}
with $g_T=3$ for the three triplet states. In a perfectly circular dot whose splitting is limited by orbital excitation, the $m=\pm1$ triplets are degenerate and $g_T=6$. This increases the required splitting by $\kT\ln2\approx0.09$~meV at 1.5~K. After a dwell time inside the window, the gate voltages move the dot out of the window. We model this exit as a linear ramp with speed $v$ of the reservoir electrochemical potential relative to the dot levels. The ramp runs from the dwell point to a point at which tunnelling is suppressed and is followed by a long hold. The populations evolve according to a master equation that we integrate exactly.

An additional measurement can reject erroneous loads. If a measurement assigns a triplet as a singlet with probability $a$ and rejects a true singlet with probability $b$, the error of the accepted loads decreases from $\epsilon_I$ to
\begin{equation}
\epsilon_H=\frac{\epsilon_I\,a}{(1-\epsilon_I)(1-b)+\epsilon_I\,a}\approx\epsilon_I\,a .
\label{eq-herald}
\end{equation}
We refer to this procedure as heralded initialization. It requires one additional measurement and with low probability a repeated load.

\subsection{Readout}
\label{sec-model-readout}

We model Pauli spin blockade readout with the charge picture of \figref{fig-concept}(c). At the readout detuning $\varepsilon_R$ the singlet branch occupies the doubly occupied charge state with probability $f(-\varepsilon_R/\kT)$ and the triplet branch with probability $f[(\EST-\varepsilon_R)/\kT]$, where $f(x)=1/(e^x+1)$. The difference between these probabilities is the spin-to-charge contrast. It is largest at the centre of the window, where
\begin{equation}
\Delta Q_{\max}=\tanh\!\left(\frac{\EST}{4\kT}\right).
\label{eq-contrast}
\end{equation}
The charge sensor is modelled as a single level of width $\gamma$ between two leads at a bias voltage $V$. When the readout electron moves between dots, the sensor level shifts by $\delta\mu$. We compute the sensor current from the Landauer formula. When the bias exceeds $\delta\mu$ and $\gamma\ll\kT$, the largest change of current between the two charge states is
\begin{equation}
\Delta I_{\max}=I_{\max}\tanh\!\left(\frac{\delta\mu}{4\kT}\right),\qquad I_{\max}=\frac{e\gamma}{4\hbar},
\label{eq-sensor}
\end{equation}
which is 0.61~nA for $\gamma=10$~\ueV. The current noise consists of an amplifier contribution and a shot-noise contribution,
\begin{equation}
S_I=S_{\rm amp}+2eF\bar I\coth\!\left(\frac{eV}{2\kT}\right),
\label{eq-noise}
\end{equation}
where $F$ is the Fano factor. At each temperature we choose the bias and the sensor level that maximize the ratio of signal to noise. The readout error then has three contributions. The first is the overlap of the two signal distributions after an integration time $t_m$. The second is relaxation of the blocked triplet during the measurement, which contributes an error $t_m/4T_1$. Here $1/T_1=1/T_{1,0}+\Gamma_{TS}\,p_T$, where $p_T$ is the thermal probability that the triplet branch occupies the doubly occupied charge state and $\Gamma_{TS}$ is the relaxation rate from that state. The third is a temperature-independent floor of $2\times10^{-4}$ that accounts for errors not included in the model. We minimize the total error with respect to $t_m$ and $\varepsilon_R$ subject to $t_m\ge0.3$~\us\ for signal settling.

With the sensor parameters of Table~\ref{tab-s1} the model yields a readout error of a few $10^{-4}$ at 150~mK. This value is lower than the SPAM error of $2.5\times10^{-3}$ measured by HRL in 2022~\cite{Blumoff2022} and the 1.1 to $1.2\times10^{-3}$ assumed in the noise models of the repetition-code experiments of the QPU~\cite{HRLQPU2026} (Table~\ref{tab-reference}), which include mechanisms that the model does not describe. For this reason we use the model only to determine the change of the error with temperature, and we report the increase of the error above its base-temperature value.

\subsection{Gates}
\label{sec-model-gates}

HRL characterizes exchange noise by the quality factor $\Nosc$ of exchange oscillations. We interpret $\Nosc$ as the number of oscillations within the $1/e$ decay time of a Gaussian envelope. For quasi-static Gaussian noise this yields the relative spread of the exchange energy and the error of a $\pi$ pulse,
\begin{equation}
\frac{\sigma_J}{J}=\frac{\sqrt2}{2\pi\Nosc},\qquad \epsilon_\pi=\frac{1}{12\,\Nosc^2}.
\label{eq-nosc}
\end{equation}
For HRL's median value $\Nosc=674$~\cite{HRLQPU2026} we obtain $\sigma_J/J=3.3\times10^{-4}$ and $\epsilon_\pi=1.8\times10^{-7}$. The accumulated error over the 37 pulses of a CNOT gate~\cite{HRLQPU2026} is about $2\times10^{-6}$ if the errors of different pulses are independent, and about $10^{-5}$ if they add coherently within groups of pulses (SM Sec.~\ref{sm-gates}). We adopt the upper value $\epsilon_{\rm cn}(T_0)=10^{-5}$ at $T_0=150$~mK.

Charge noise increases with temperature. In the model of Dutta and Horn the noise originates from thermally activated defects, and its power increases in proportion to $\kT$ when the distribution of activation energies is approximately flat over the relevant energy range~\cite{DuttaHorn1981,Connors2019}. Paladino et~al.\ review this model~\cite{Paladino2014}. Connors et~al.\ found that the noise power in Si/SiGe dots increases on average linearly with temperature between 50~mK and 1~K, with large variations between dots~\cite{Connors2019}. Petit et~al.\ measured a noise amplitude at 1~Hz that rises linearly from about 2~\ueV$/\sqrt{\rm Hz}$ at 0.1~K to about 12~\ueV$/\sqrt{\rm Hz}$ at 4~K in a $^{28}$Si MOS device, and they attribute the low-temperature offset of this line to electrical noise~\cite{Petit2018}. If the temperature-dependent part of the amplitude grows in proportion to $T$, the noise power grows as $T^2$. Taken at face value the fitted line implies only a 2.6-fold rise of the amplitude between 0.15 and 1.5~K, which is milder than a linear rise of the noise power. We take the noise power to be proportional to $T^\beta$. The central case $\beta=1$ extrapolates the data of Connors et~al.\ beyond 1~K, and the pessimistic case $\beta=2$ extrapolates the interpretation of Petit et~al. Then
\begin{equation}
\begin{gathered}
\Nosc(T)=\Nosc(T_0)\left(\frac{T}{T_0}\right)^{-\beta/2},\\
\epsilon_{\rm cn}(T)=\epsilon_{\rm cn}(T_0)\left(\frac{T}{T_0}\right)^{\beta}.
\end{gathered}.
\label{eq-beta}
\end{equation}

Exchange pulses also displace the electron wave functions, and an electron that occupies an excited valley or orbital state at the time of a pulse produces an incorrect exchange energy. The probability that a given dot is excited is
\begin{equation}
n(T)=\frac{e^{-\Ev/\kT}+2e^{-\Eorb/\kT}}{1+e^{-\Ev/\kT}+2e^{-\Eorb/\kT}},
\label{eq-n}
\end{equation}
where the factor 2 accounts for the two lowest orbital excitations. Each pulse involves two electrons, and we assume that an excited electron causes an error in its pulse with probability $\eta$. A gate that consists of $N_p$ pulses then acquires the additional error
\begin{equation}
\epsilon_{\rm heat}=2\,\eta\,N_p\,n(T).
\label{eq-heat}
\end{equation}
We use $\eta=0.3$ with a range from 0.1 to 1, and $N_p=37$ for a CNOT gate. The condition $\epsilon_{\rm heat}\le\epsilon$ requires the lowest excitation energy to satisfy
\begin{equation}
E_{\min}\gtrsim\kT\ln\frac{2\eta N_pg}{\epsilon},
\label{eq-emin}
\end{equation}
which is Eq.~\eqref{eq-rule} with $N=2\eta N_p$. Here $g$ equals 1 when the valley excitation is the lowest and increases to 3 when the valley and the two orbital excitations are nearly degenerate.

\subsection{Idling at the leakage-protected point}
\label{sec-model-lpi}

An idle qubit at $J=0$ dephases in the hyperfine field and can leak out of the logical subspace through magnetic-field gradients~\cite{Kerckhoff2021,Sun2024}, a decay that Ladd analysed for triple dots at high field~\cite{Ladd2012}. Broz et~al.\ showed that a triangular qubit held at an idle point with equal exchange switched on along all three sides is protected against this leakage~\cite{Broz2026LPI}. We refer to this operating point as the leakage-protected idle (LPI) point. The protection arises because the qubit doublets are then separated from the quadruplet by a gap $E_g=3J/2$. Weinstein and Hellberg had proposed protecting exchange-only qubits with permanently active exchange in combination with a global magnetic field~\cite{WeinsteinHellberg2005}, and Shim and Tahan analysed always-on exchange-only qubits operated at a charge-noise sweet spot~\cite{ShimTahan2016}. The cost of this protection is an exposure to charge noise. Fluctuations $\delta J_{ij}$ of the three exchange energies split the two qubit doublets by $\Delta$, with
\begin{equation}
\begin{split}
\Delta^2={}&\delta J_{12}^2+\delta J_{23}^2+\delta J_{13}^2\\
&-\delta J_{12}\delta J_{23}-\delta J_{23}\delta J_{13}-\delta J_{13}\delta J_{12}.
\end{split}
\label{eq-lpi}
\end{equation}
For fluctuations of size $\sigma_J$ with pair correlation $\rho$, the root-mean-square splitting is $\Delta_{\rm rms}=\sqrt{3(1-\rho)}\,\sigma_J$. The qubit then dephases on the time scale $\tilde T_2^*=\sqrt2\,\hbar/\Delta_{\rm rms}$. Because $\sigma_J$ is proportional to $J$ in this model, this time decreases as $1/E_g$. Section~\ref{sec-res-gates} compares this law with the weaker dependence measured by Broz et~al.

\subsection{Cooling power}
\label{sec-model-power}

A refrigerator that extracts heat at temperature $T$ and rejects it at $T_w=300$~K requires at least the Carnot work $(T_w-T)/T$ for each unit of heat extracted. Practical machines achieve a fraction $f(T)$ of the Carnot efficiency. The electrical input power per watt of heat removed is then the specific power
\begin{equation}
{\rm SP}(T)=\frac{T_w-T}{f(T)\,T}.
\label{eq-sp}
\end{equation}
We use $f=0.15$ at 1.8~K~\cite{Parma2014} and $f=0.25$ at 4.2~K, which lies between the values of about 0.2 and 0.3 implied by Ref.~\cite{Parma2014}. For a dilution refrigerator we use a cooling power of 1~mW at 0.1~K, the specification of the refrigerator used in Ref.~\cite{HRLQPU2026}. Krinner et~al.\ measured 0.54~mW at 100~mK on a smaller system operated at an increased circulation rate~\cite{Krinner2019}. The refrigerator of Ref.~\cite{HRLQPU2026} is precooled by three pulse-tube cryocoolers of a type whose compressor draws 12 to 13~kW~\cite{HRLQPU2026,Hao2022}. The compressors alone thus draw 36 to 39~kW before pumps and water chillers are counted. We take 40~kW for the complete system, or $4\times10^7$ watts per watt at 0.1~K. This value lies at the low end of the plausible range and therefore understates the saving at 1.5~K. System-level studies have assumed far more efficient dilution refrigerators. Fellous-Asiani et~al.\ assume Carnot-efficient cryogenics in their main analysis~\cite{FellousAsiani2023}, and Martin et~al.\ take 15\% of the Carnot efficiency between 10~mK and 10~K~\cite{Martin2022}. The latter corresponds to about 20~W per milliwatt at 0.1~K and is two thousand times less than our estimate. The difference arises because the electrical power of a present system is dominated by its pulse-tube precooling, which runs at full power whatever the heat load at 0.1~K. We therefore also evaluate the idealized case. Between the reference points at 0.1, 1.8 and 4.2~K we interpolate $f$ as a power law in $T$. This yields ${\rm SP}=282$ watts per watt at 4.2~K, 1100 at 1.8~K, 2140 at 1.5~K and $4\times10^7$ at 0.1~K. A commercial pulse-tube cryocooler at 4.2~K requires about 4400 to 4800 watts per watt~\cite{Hao2022}, consistent with the 1 to 2\% of the Carnot efficiency typical of small cryocoolers~\cite{Radebaugh2009,terBrake2002}. Our values thus assume the large plants that a system with a million qubits would employ. We compare three architectures for $N$ qubits in which each qubit imposes a heat load $q$ on the coldest stage and is served by a controller that dissipates a power $p_c$,
\begin{align}
P_A&=N\left[q\,{\rm SP}(0.1~{\rm K})+p_c\,{\rm SP}(4.2~{\rm K})\right],\nonumber\\
P_B&=N\left[q\,{\rm SP}(1.5~{\rm K})+p_c\,{\rm SP}(4.2~{\rm K})\right],\label{eq-power}\\
P_C&=N\,(q+p_c)\,{\rm SP}(1.5~{\rm K}).\nonumber
\end{align}
In architecture A the qubits are at 0.1~K and the controller is at 4.2~K, as in present systems. In architecture B the qubits are at 1.5~K and the controller remains at 4.2~K. In architecture C both are at 1.5~K. We take $p_c=1$ or 10~mW and $q=1.1$~\textmu W, which is the upper bound implied by HRL's total heat load on the qubit chip of less than 20~\textmu W for 18 qubits~\cite{HRLQPU2026}. The present controller dissipates at most 3.5~W for 18 qubits or about 0.19~W per qubit~\cite{HRLQPU2026}, so these values assume further progress in low-power cryogenic CMOS~\cite{Xue2021,Pauka2021,Bartee2025,GonzalezZalba2021}.

\subsection{Effect of an additional error on a surface code}
\label{sec-model-code}

To assess the significance of an additional physical error, we use the standard scaling of the surface code. Below the threshold $p_{\rm th}$ the logical error rate decreases as $(p/p_{\rm th})^{(d+1)/2}$ with the code distance $d$~\cite{Fowler2012}. An additional error $\delta p$ on top of a baseline error $p$ multiplies the logical error rate by
\begin{equation}
\left(1+\frac{\delta p}{p}\right)^{(d+1)/2},
\label{eq-penalty}
\end{equation}
or equivalently requires a larger distance $d'$ given by $(d'+1)\ln[p_{\rm th}/(p+\delta p)]=(d+1)\ln(p_{\rm th}/p)$. We use $p=10^{-3}$ and the conventional threshold $p_{\rm th}=10^{-2}$. The fit of Ref.~\cite{Fowler2012} gives $p_{\rm th}=0.57$\% for its error model. This value leaves the factor of Eq.~\eqref{eq-penalty} unchanged and raises the required distance $d'$, as quantified in Sec.~\ref{sec-res-budget}.
\section{Results}
\label{sec-results}

\subsection{The two-electron singlet-triplet splitting}
\label{sec-res-gap}

\begin{figure*}[t]
\centering
\includegraphics[width=\textwidth]{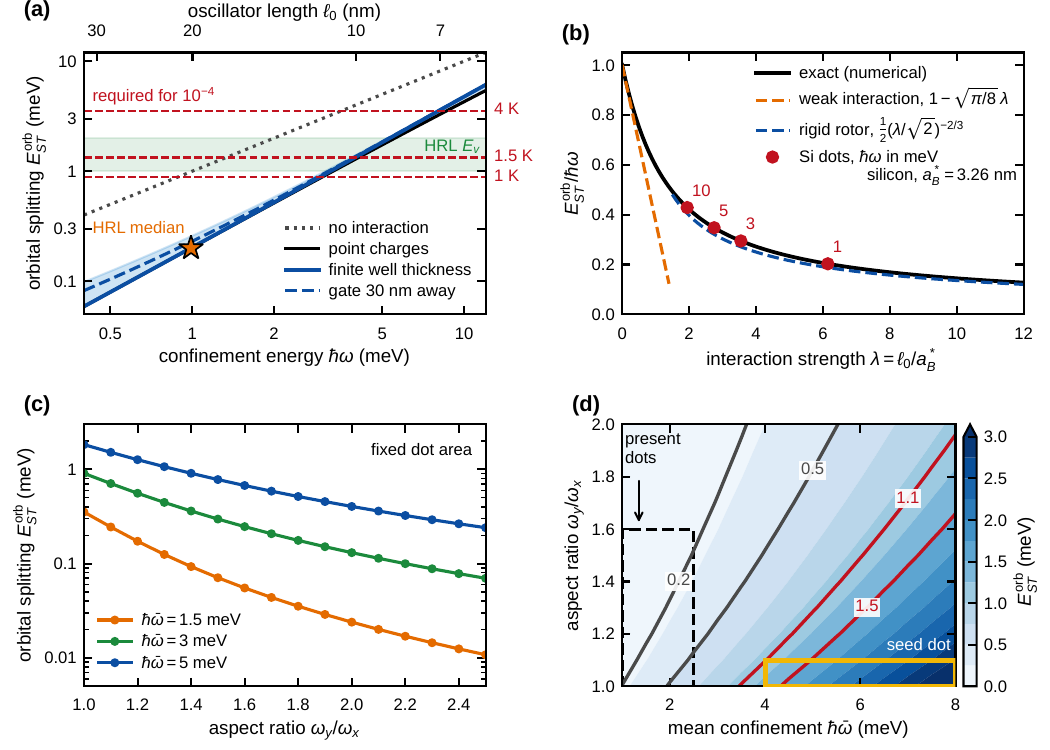}
\caption{The two-electron singlet-triplet splitting of a Si/SiGe quantum dot. (a) Orbital splitting $\ESTorb$ as a function of the confinement energy $\hbar\omega$ for a circular dot. The dotted line is the result without interaction. The solid lines are for point charges (black) and for a quantum well of finite thickness (blue). The dashed line includes a metal gate at a distance of 30~nm, and the shaded band extends to gate distances of 20~nm. Red dashed lines mark the splitting required for an initialization error of $10^{-4}$ at 1, 1.5 and 4~K. The star marks HRL's median splitting of about 0.2~meV~\cite{HRLQPU2026}, and the green band marks HRL's valley splittings. The top axis gives the oscillator length $\ell_0$. (b) The same splitting in units of $\hbar\omega$ as a function of the interaction parameter $\lambda=\ell_0/a_B^*$, together with the weak-interaction and rigid-rotor limits of Eq.~\eqref{eq-limits}. The points mark silicon dots with $\hbar\omega=1$, 3, 5 and 10~meV. (c) Orbital splitting as a function of the aspect ratio at fixed mean confinement energy $\hbar\bar\omega$. (d) Map of $\ESTorb$ as a function of the mean confinement energy and the aspect ratio. Grey contours mark 0.2 and 0.5~meV, and red contours mark 1.1 and 1.5~meV. The dashed box indicates the range inferred for present dots, and the yellow box indicates the seed-dot design of Sec.~\ref{sec-module}.}
\label{fig-gap}
\end{figure*}

Figure~\ref{fig-gap}(a) shows the orbital singlet-triplet splitting of a circular dot as a function of its confinement energy. In the absence of interaction the splitting would equal $\hbar\omega$. The Coulomb interaction reduces it strongly. For point charges the splitting is 0.20~meV at $\hbar\omega=1$~meV, 0.88~meV at 3~meV, 1.74~meV at 5~meV and 4.28~meV at 10~meV. These values correspond to a fraction of $\hbar\omega$ that increases from 20\% at 1~meV to 43\% at 10~meV. The physical origin of this reduction is the Coulomb repulsion, which localizes the two electrons on opposite sides of the dot. The electrons then form a small rotor, and the lowest triplet excitation is a slow rotation of this rotor and not a promotion of one electron to the next single-particle orbital. Figure~\ref{fig-gap}(b) shows this behaviour. All silicon dots of interest have $\lambda$ between 2 and 6, where the exact splitting is already close to the rigid-rotor limit and far from the weak-interaction limit. The finite thickness of the quantum well softens the interaction and increases the splitting slightly. A metal gate at a distance of 30~nm screens the interaction and increases the splitting by 13\% at 1~meV. The increase is only 1.6\% at 4~meV and 1.1\% at 5~meV, because screening affects the interaction only at distances that exceed the size of a small dot.

In our model HRL's median splitting of about 0.2~meV corresponds to a circular dot with $\hbar\omega\approx1$~meV. This agrees with HRL's finding that the two-electron splittings of its devices are consistent with orbital-limited excitations~\cite{HRLQPU2026,Jones2019} and with configuration-interaction studies that report strong correlation in silicon dots~\cite{Ercan2021,Ercan2022,AbadilloUriel2021,Yannouleas2022}. The present calculation adds a quantitative map from the size and the shape of a dot to its splitting over the full range required for operation at elevated temperature. In devices with a small valley splitting the two-electron splitting is limited by the valley triplet instead, as described by Eq.~\eqref{eq-cap}. For example, Dodson et~al.\ report singlet-triplet splittings of 22 to 59~\ueV\ in a single dot whose valley splitting ranged from 36 to 87~\ueV\ and whose orbital splitting ranged from 1.69 to 2.26~meV as its confinement was tuned~\cite{Dodson2022}.

For an initialization error of $10^{-4}$ at 1.5~K without heralding, Eq.~\eqref{eq-eq} requires $\EST=1.33$~meV. A circular dot reaches this splitting at $\hbar\omega=3.97$~meV for a quantum well of finite thickness, and at 4.08~meV for point charges. A splitting of 1.5~meV requires 4.33~meV. A splitting of 1.1~meV is sufficient when one heralding round is used and requires 3.45~meV. Such dots have oscillator lengths near 10~nm. They are small but not extreme. Operation at 4~K would require splittings of 3.6 to 5.1~meV and hence confinement energies of about 8 to 10.6~meV, which we consider unrealistic for gate-defined dots. For this reason we target the temperature range from 1 to 1.5~K and not 4~K.

The shape of the dot is as important as its size. Figure~\ref{fig-gap}(c) shows the splitting at fixed dot area as a function of the aspect ratio. At $\hbar\bar\omega=5$~meV the splitting is 1.83~meV for a circular dot and 1.52~meV at an aspect ratio of 1.1. It falls to 1.27~meV at an aspect ratio of 1.2, to 0.78~meV at 1.5 and to 0.40~meV at 2. In an elongated dot the two electrons can be separated along the axis of weaker confinement, and the triplet then costs little energy. Even a small elongation has a large effect, consistent with the strong suppression of the singlet-triplet splitting by anisotropy that Abadillo-Uriel et~al.\ found for silicon hole dots~\cite{AbadilloUriel2021}. At $\hbar\bar\omega=1.5$~meV an aspect ratio of only 1.2 reduces the splitting by half from 0.35 to 0.17~meV. Elongation is thus a likely origin of the spread of splittings in present devices. The design map in \figref{fig-gap}(d) combines size and shape. Present dots lie in the lower left part of the map, where the splitting is below 0.5~meV. A seed dot with $\hbar\bar\omega=4$~meV and an aspect ratio of 1.1 has a splitting of about 1.1~meV, and a seed dot with $\hbar\bar\omega\ge5$~meV and an aspect ratio of at most 1.1 has a splitting of at least 1.5~meV.

These results depend only weakly on the material parameters. For $\epsilon_r$ between 10.5 and 12.9 and $m^*$ between $0.17\,m_0$ and $0.21\,m_0$, the confinement energy required for a splitting of 1.5~meV ranges from 4.1 to 4.6~meV (SM \figref{fig-s1}). The valley splitting must nevertheless exceed the orbital splitting by a clear margin. Equation~\eqref{eq-cap} caps the two-electron splitting at the energy of the valley triplet. In the measurements of Dodson et~al.\ this energy stayed well below $\Ev$, at about $0.63\,\Ev$ for the example values that they report~\cite{Dodson2022}. Valley splittings between about 20 and 270~\ueV\ have been reported for Si/SiGe dots~\cite{Dodson2022}, and such values would hold the splitting far below the target. A seed dot therefore needs $\Ev\gtrsim1.6\,\EST$, which is about 1.8~meV for a splitting of 1.1~meV and 2.4~meV for 1.5~meV. Configuration-interaction calculations place the valley triplet closer to $\Ev$ when valley-orbit coupling is weak~\cite{Ercan2021,Ercan2022}, so this rule is conservative for such dots. HRL's valley splittings of 1 to 2~meV~\cite{HRLQPU2026} are marginal for this purpose, and a dot with a valley splitting of about 1~meV would limit $\EST$ to well below the target of 1.1~meV. Germanium in the quantum well or broadened and engineered interfaces raise the average valley splitting and reduce the fraction of dots with small splittings~\cite{McJunkin2022,PaqueletWuetz2022,Marcks2025,Stehouwer2025}, and theory predicts larger and deterministic enhancements for idealized germanium profiles~\cite{Losert2023}. Whether these approaches add margin above 1 to 2~meV remains to be shown.

The confinement energy that a gate electrode can produce is limited by electrostatics, and a simple estimate shows that the required values are attainable (SM Sec.~\ref{sm-electrostatics}). Consider a disc-shaped gate of radius $a$ at a height $z$ above the electrons. The gate is held at a voltage $V_d$ relative to its surroundings. If surface states pin the potential of the whole surface, as in the equipotential model of Ref.~\cite{Davies1995}, the potential below the surface follows from the Poisson integral for a half-space. A surface charge that stays frozen when the gate voltage changes gives a different potential, and the two descriptions can differ substantially~\cite{Davies1995}. We use the pinned surface, and the curvature of its potential at the centre determines the confinement energy. It is largest for $a=\sqrt{2/3}\,z$, where
\begin{equation}
\hbar\omega_{\max}=\frac{\hbar}{z}\left[\left(\frac35\right)^{5/2}\frac{eV_d}{m^*}\right]^{1/2}.
\label{eq-hwmax}
\end{equation}
For $V_d=0.5$~V this bound is 4.7~meV at $z=50$~nm and 7.9~meV at $z=30$~nm. A single plunger gate whose radius is matched to the depth of the quantum well can thus produce a seed dot, provided that the well is not too deep. The estimate neglects the other gates and electrons and is intended as a design guide. It yields two rules. The confinement energy scales as $\sqrt{V_d}/z$ so that a shallower quantum well is more effective than a larger gate voltage. The optimal plunger radius is about 0.8 times the depth. Gate control of the two-electron splitting has been demonstrated before. Shi et~al.\ tuned the singlet-triplet splitting of a few-electron Si/SiGe dot with gate voltages more than a decade ago~\cite{Shi2011}.

\subsection{Initialization}
\label{sec-res-prep}

\begin{figure*}[t]
\centering
\includegraphics[width=\textwidth]{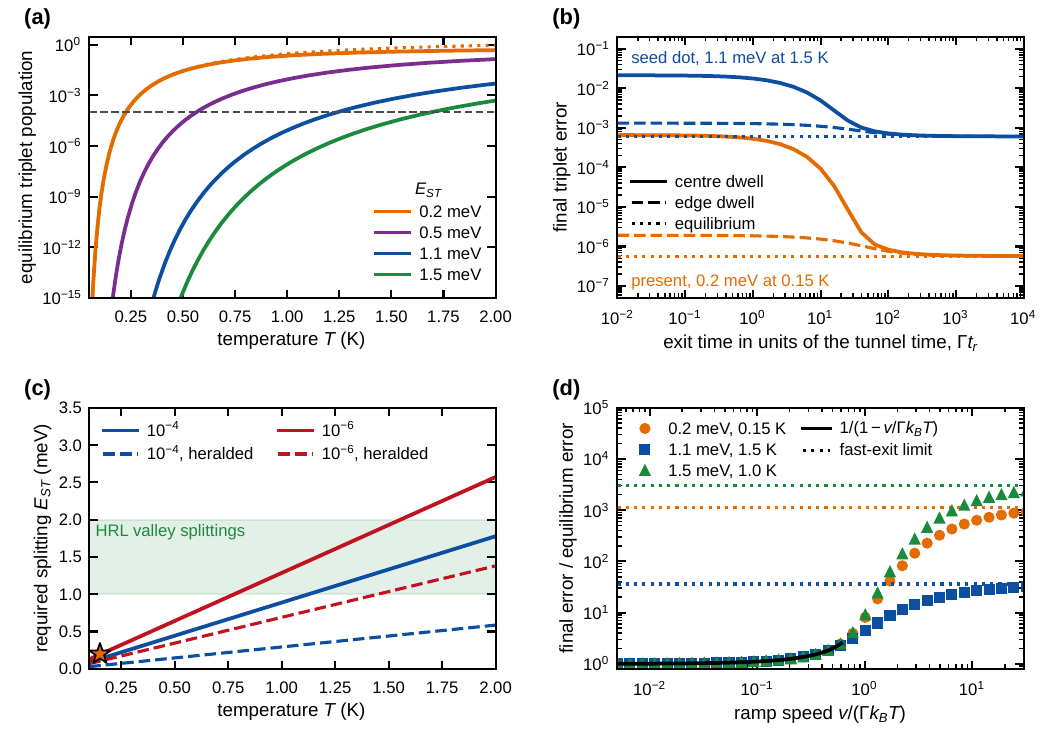}
\caption{Singlet initialization. (a) Equilibrium triplet probability of Eq.~\eqref{eq-eq} as a function of temperature for four values of the singlet-triplet splitting. The dotted line is $3e^{-\EST/\kT}$ for 0.2~meV. (b) Final triplet error of the kinetic model as a function of the exit time $t_r$ in units of the tunnelling time $1/\Gamma$. Orange denotes the present splitting of 0.2~meV at 150~mK, and blue denotes a 1.1~meV seed dot at 1.5~K. Solid lines start from a dwell at the centre of the loading window, and dashed lines from a dwell near its triplet edge. Dotted lines give the equilibrium value. (c) Splitting required for an initialization error of $10^{-4}$ or $10^{-6}$, with and without one heralding round with an assignment error of $10^{-3}$. The star marks the present splitting at 150~mK. (d) Final error divided by the equilibrium error as a function of the exit speed $v$ in units of $\Gamma\kT$, for three cases with a dwell at the centre of the window. Symbols are results of the kinetic model and the solid line is the slow-exit law of Eq.~\eqref{eq-slow}. Dotted lines give the fast-exit limit of Eq.~\eqref{eq-fast}.}
\label{fig-prep}
\end{figure*}

Figure~\ref{fig-prep}(a) shows the equilibrium triplet error. For the present splitting of 0.2~meV it is $5.7\times10^{-7}$ at 150~mK, $1.3\times10^{-3}$ at 0.3~K, $2.8\times10^{-2}$ at 0.5~K and 0.23 at 1~K. At 1.5~K it reaches 0.39, so that nearly 40\% of the loads end in a triplet. A splitting of 1.1~meV gives $6.0\times10^{-4}$ at 1.5~K, and a splitting of 1.5~meV gives $2.7\times10^{-5}$.

The equilibrium value assumes that the populations follow the gate voltages adiabatically. This assumption fails when the gate voltages leave the loading window quickly, and the resulting non-equilibrium population constitutes a second thermal error channel. At the dwell point the singlet transition lies only an energy $\delta w$ below the reservoir electrochemical potential. The dot thus spends a fraction of about $2e^{-\delta w/\kT}$ of the time in the doublet state, in which one electron has been added or removed. If the exit is much faster than tunnelling, this doublet population is frozen. It is resolved later at a point where both two-electron states are accessible, and about three quarters of it relaxes into the triplet. The resulting error is
\begin{equation}
\epsilon_{\rm fast}\approx3e^{-\EST/\kT}+\tfrac32\,e^{-\delta w/\kT}.
\label{eq-fast}
\end{equation}
The second term depends on $\delta w$ and not on $\EST$. For a dwell at the centre of the window $\delta w=\EST/2$, so that this term scales as $e^{-\EST/2\kT}$ and can exceed the first term by orders of magnitude. For the present splitting at 150~mK it amounts to $6.6\times10^{-4}$, which is about a thousand times the equilibrium value. The prefactor of 3/2 assumes equal tunnelling rates into all final states and is therefore an estimate (SM Sec.~\ref{sm-prep}). The freezing of charge populations during fast gate ramps also governs the non-adiabatic initialization of dynamic quantum dots, where capture can be athermal~\cite{Kashcheyevs2010,Fricke2013}. Selective initialization of quantum-dot states by control of tunnelling rates has also been demonstrated~\cite{Wenz2019}.

The dwell point, ramp time and tunnelling rates of HRL's devices are not known to us. In the protocol of Blumoff et~al.\ the dot leaves the loading boundary between the (2,0) and (3,0) charge states by a fast jump and then passes the anticrossing between (2,0) and (1,1) in a ramp of order 10 to 100~ns~\cite{Blumoff2022}. If such a jump is fast compared with tunnelling, the non-equilibrium term of Eq.~\eqref{eq-fast} can appear. HRL estimates an initialization error of about $5\times10^{-9}$ for its present devices under the assumption of loading close to equilibrium~\cite{HRLQPU2026}. A Boltzmann factor with HRL's stated splitting of 200~\ueV\ and temperature of 150~mK gives $1.9\times10^{-7}$, and Eq.~\eqref{eq-eq} with $g_T=3$ gives $5.7\times10^{-7}$. Either value is far below the measured SPAM error. For these reasons we present the non-equilibrium term only as a possible contribution to the unexplained part of the SPAM error~\cite{Blumoff2022}, and we propose a direct test in Sec.~\ref{sec-tests}.

Figure~\ref{fig-prep}(b) shows how this term is suppressed as the exit becomes slower. For the present dot at 150~mK with a dwell at the centre of the window, the error decreases from $6.6\times10^{-4}$ in the fast limit to $8.3\times10^{-7}$ at $\Gamma t_r=100$ and $5.9\times10^{-7}$ at $\Gamma t_r=1000$. The equilibrium value is $5.7\times10^{-7}$. A dwell near the triplet edge of the window brings $\delta w$ close to $\EST$ and thereby reduces the fast-exit error, but does not remove it. The same behaviour is found for a 1.1~meV seed dot at 1.5~K.

For a slow exit we obtain a simple closed-form law. When the reservoir electrochemical potential moves at speed $v$ relative to the dot levels, the equilibrium doublet population decreases as $e^{-vt/\kT}$. The actual population relaxes towards it at the rate $\Gamma$. The actual population then settles at a fixed multiple of the equilibrium value, and the final error is
\begin{equation}
\epsilon=\frac{\epsilon_{\rm eq}}{1-v/\Gamma\kT},\qquad v<\Gamma\kT .
\label{eq-slow}
\end{equation}
The law assumes $\EST\gg\kT$ and a constant relaxation rate of the doublet. Figure~\ref{fig-prep}(d) shows that it agrees without any adjustable parameter with the full kinetic model to within 0.1\% for $v/\Gamma\kT\le0.3$ and to within 2\% at $v/\Gamma\kT=0.5$ in all three cases considered. For faster exits the error approaches the fast-exit limit of Eq.~\eqref{eq-fast}. In practice the exit speed should remain below about $0.1\,\Gamma\kT$, which limits the excess error to 11\%. Equivalently, the exit should last at least ten tunnelling times for each $\kT$ of energy that it spans. For a span of about 16~$\kT$ and $\Gamma=5\times10^{7}~{\rm s}^{-1}$ ($1/\Gamma=20$~ns), this corresponds to about 3~\us. Since the required span scales with $\kT$, the number of tunnelling times required by this condition does not increase with temperature.

One heralding round as described by Eq.~\eqref{eq-herald} relaxes the requirement on the splitting further. Figure~\ref{fig-prep}(c) shows the splitting required for errors of $10^{-4}$ and $10^{-6}$. At 1.5~K one heralding round with $a=10^{-3}$ reduces the splitting required for $10^{-6}$ from 1.93 to 1.04~meV. The design readout of Sec.~\ref{sec-res-readout} has $a\approx b\approx2.9\times10^{-4}$ at 1.5~K. With this readout a 1.1~meV seed dot reaches an initialization error of $1.8\times10^{-7}$, and fewer than one load in a thousand has to be repeated. Heralding is not specific to exchange-only qubits, but it is particularly convenient for them because the dot pair used for readout is also the pair used for initialization.

\subsection{Readout}
\label{sec-res-readout}

\begin{figure*}[t]
\centering
\includegraphics[width=\textwidth]{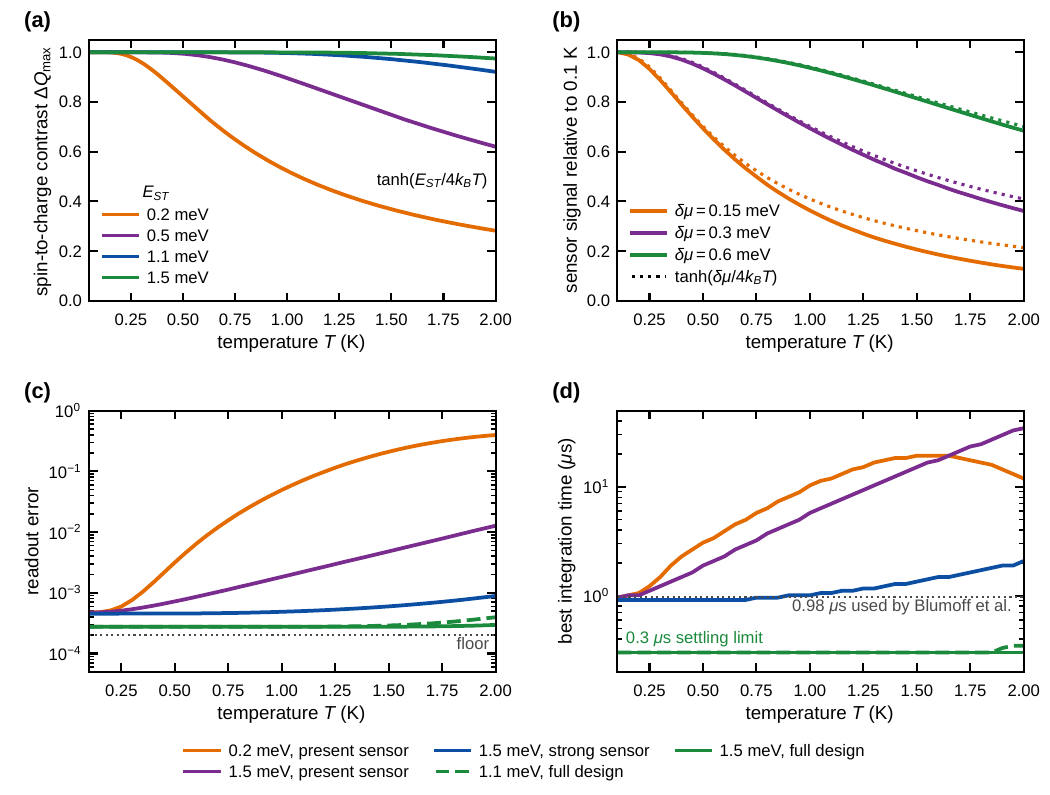}
\caption{Pauli spin blockade readout as a function of temperature. (a) Spin-to-charge contrast of Eq.~\eqref{eq-contrast} at the centre of the detuning window for four values of the singlet-triplet splitting. (b) Largest sensor signal relative to its value at 0.1~K for three level shifts $\delta\mu$, from the Landauer model (solid lines) and from the law $\tanh(\delta\mu/4\kT)$ of Eq.~\eqref{eq-sensor} (dotted lines). (c) Optimized readout error for five cases. Orange denotes the present splitting of 0.2~meV with the present sensor, and purple a 1.5~meV splitting with the present sensor. Blue denotes a 1.5~meV splitting with a strongly coupled sensor ($\delta\mu=0.6$~meV and bias up to 1~mV). Green denotes the full design with a lower-noise amplifier, for splittings of 1.1~meV (dashed) and 1.5~meV (solid). The dotted line is the temperature-independent floor of $2\times10^{-4}$. (d) Integration time that minimizes the error in (c), with the line styles of (c) given in the legend below the panels. The upper dotted line marks the integration time of 0.98~\us\ used by Blumoff et~al.~\cite{Blumoff2022}, and the lower line marks the settling limit of 0.3~\us.}
\label{fig-readout}
\end{figure*}

Thermal excitations affect readout at two separate stages, which \figref{fig-readout} treats in turn. The first stage is the conversion of the spin state into a charge state. Its contrast given by Eq.~\eqref{eq-contrast} decreases as $\tanh(\EST/4\kT)$ [\figref{fig-readout}(a)]. For the present splitting it is 0.96 at 0.3~K, 0.82 at 0.5~K, 0.52 at 1~K and only 0.37 at 1.5~K. For splittings of 1.1 and 1.5~meV it remains at 0.97 and 0.99 at 1.5~K. The second stage is the charge sensor, whose largest signal decreases as $\tanh(\delta\mu/4\kT)$ [\figref{fig-readout}(b)]. We assume $\delta\mu=0.15$~meV for present sensors. For this value the law gives 0.90 of the full signal at 0.3~K, 0.70 at 0.5~K, 0.41 at 1~K and 0.28 at 1.5~K. The full Landauer model decreases slightly faster, because the bias voltage is limited and the sensor level cannot always be placed at the optimal position. A sensor with $\delta\mu=0.6$~meV retains 0.94 of its signal at 1~K and 0.82 at 1.5~K. Such a level shift requires a small sensor dot with a charging energy of a few meV and a strong capacitive coupling to the readout dot. Sensors designed for operation above 1~K address the same problem by a different route. A double-island single-electron transistor senses through resonant tunnelling between two quantized island states, which avoids the thermal broadening of the reservoir Fermi distribution. Such a sensor retains a single-shot charge-readout fidelity above 99\% up to 8~K~\cite{Huang2021}.

Figure~\ref{fig-readout}(c) combines both effects with the noise model of Eq.~\eqref{eq-noise}. With the present splitting and sensor the readout error is $4.8\times10^{-4}$ at 150~mK and $7.6\times10^{-4}$ at 0.3~K. It rises to $3.2\times10^{-3}$ at 0.5~K, $1.2\times10^{-2}$ at 0.7~K, $4.9\times10^{-2}$ at 1~K and 0.21 at 1.5~K. An increased splitting alone improves the readout but is not sufficient. With a 1.5~meV splitting and the present sensor the error at 1.5~K is $4.8\times10^{-3}$. A strongly coupled sensor reduces it to $6.0\times10^{-4}$. An amplifier with a current noise of 30~fA$/\sqrt{\rm Hz}$ instead of 100~fA$/\sqrt{\rm Hz}$ reduces it further to $2.8\times10^{-4}$, which is essentially the base-temperature value of $2.75\times10^{-4}$ of the same design. With a 1.1~meV splitting the full design gives $2.9\times10^{-4}$ at 1.5~K. We expect such an amplifier to be easier to realize on the 1.5~K stage, where it can sit next to the qubit chip with a short connection of small input capacitance and where far more cooling power is available than at 0.1~K.

Figure~\ref{fig-readout}(d) shows the integration time that minimizes the error. For the present design it increases from 1~\us\ at 150~mK to 19~\us\ at 1.5~K, because the signal decreases while the noise does not. The full design remains at the settling limit of 0.3~\us\ up to about 1.8~K. In 1~\us\ the present sensor gives a signal-to-noise ratio of 8.1 at 150~mK, and the design sensor gives 22.5 at 1.5~K (SM \figref{fig-s3}). A readout station at elevated temperature is thus not slower than one at base temperature, provided that the singlet-triplet splitting and the sensor coupling are increased together.
\subsection{Gates and idling}
\label{sec-res-gates}

\begin{figure*}[t]
\centering
\includegraphics[width=\textwidth]{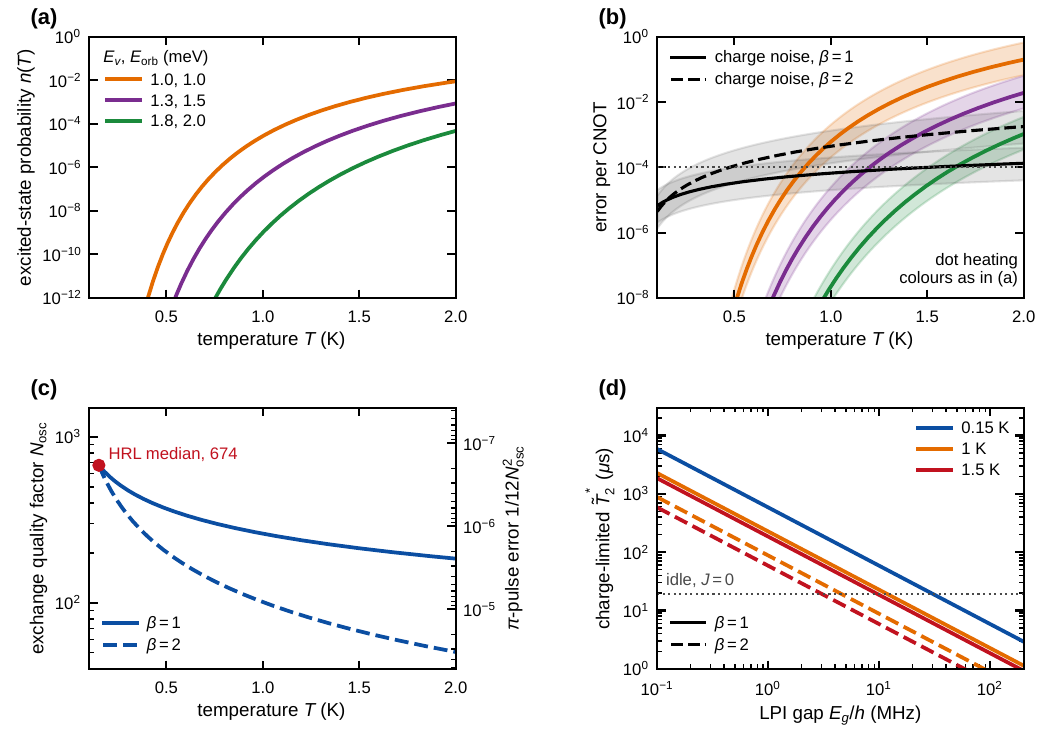}
\caption{Gates and idling in an exchange-only processor at elevated temperature. (a) Probability $n(T)$ of Eq.~\eqref{eq-n} that a dot occupies an excited valley or orbital state for the weakest dots of present devices, an intermediate case and the design dots. (b) Additional error per CNOT gate from thermal excitation of the dots according to Eq.~\eqref{eq-heat} in the colours of (a). Lines correspond to $\eta=0.3$ and bands span $\eta$ from 0.1 to 1. Black lines show the CNOT error from charge noise according to Eq.~\eqref{eq-beta} for $\beta=1$ (solid) and $\beta=2$ (dashed). Grey bands correspond to base values between $3\times10^{-6}$ and $3\times10^{-5}$. (c) Exchange quality factor as a function of temperature scaled from HRL's median value of 674 at 150~mK~\cite{HRLQPU2026}. The right axis gives the corresponding $\pi$-pulse error. (d) Dephasing time due to charge noise at the leakage-protected idle point as a function of the gap $E_g$, for three temperatures and $\beta=1$ (solid) or $\beta=2$ (dashed). The dotted line marks the dephasing time of 19.3~\us\ of an idle qubit at $J=0$~\cite{HRLQPU2026}.}
\label{fig-gates}
\end{figure*}

Thermal excitations affect gate operations through two charge-mediated mechanisms. The first is the thermal population of excited valley and orbital states. Figure~\ref{fig-gates}(a) shows the excitation probability $n(T)$ of Eq.~\eqref{eq-n}. For the weakest dots of present devices with $\Ev=\Eorb=1.0$~meV it is $2.7\times10^{-5}$ at 1~K and $1.3\times10^{-3}$ at 1.5~K. For dots with $\Ev=1.8$~meV and $\Eorb=2.0$~meV it is only $1.3\times10^{-6}$ at 1.5~K. Figure~\ref{fig-gates}(b) converts these probabilities into an error per CNOT gate with Eq.~\eqref{eq-heat}. The weakest dots add $6.1\times10^{-4}$ at 1~K and $2.9\times10^{-2}$ at 1.5~K. Dots with $\Ev=1.3$~meV and $\Eorb=1.5$~meV add $7.5\times10^{-6}$ at 1~K but $1.4\times10^{-3}$ at 1.5~K. The design dots add $2.3\times10^{-8}$ at 1~K and $2.8\times10^{-5}$ at 1.5~K. The steep temperature dependence of these curves is a direct consequence of the thermal-margin rule. For an additional error of $10^{-4}$ per CNOT, Eq.~\eqref{eq-emin} requires a lowest excitation energy of 1.06 to 1.16~meV at 1~K and 1.59 to 1.73~meV at 1.5~K. This corresponds to 12.3 to 13.4~$\kT$. HRL's valley splittings of 1.04 and 1.81~meV~\cite{HRLQPU2026} lie on either side of this range, so that the dot-to-dot variation of the valley splitting will determine the fraction of dots in a real array that satisfy the requirement. Using a microscopic phonon model Brooks et~al.\ found that coupling to an excited orbital state dominates the exchange gate error above about 0.3~K, in calculations for a singlet-triplet double dot up to about 0.8~K~\cite{Brooks2024}. This finding supports the present description, although its use at 1.5~K is an extrapolation. The parameter $\eta$ summarizes the microscopic details. The bands in \figref{fig-gates}(b) show that a tenfold change of $\eta$ shifts the required energy by only $\kT\ln10\approx0.3$~meV at 1.5~K.

The second mechanism is charge noise. If the noise power increases linearly with temperature ($\beta=1$), $\Nosc$ decreases from 674 at 150~mK to 261 at 1~K and to 213 at 1.5~K [\figref{fig-gates}(c)]. The CNOT error due to charge noise then increases from $10^{-5}$ to $6.7\times10^{-5}$ at 1~K and to $10^{-4}$ at 1.5~K. In the pessimistic case $\beta=2$ suggested by the interpretation of Petit et~al.~\cite{Petit2018}, $\Nosc$ decreases to 101 at 1~K and to 67 at 1.5~K. The CNOT error then reaches $4.4\times10^{-4}$ and $10^{-3}$, respectively. The difference between these two cases is the largest uncertainty of the present analysis, and a single measurement of $\Nosc$ as a function of temperature on an exchange-only device would resolve it (Sec.~\ref{sec-tests}). Symmetric exchange operation suppresses the first-order sensitivity of the exchange energy to detuning noise~\cite{Martins2016,Reed2016}. HRL's devices already use symmetric operation~\cite{Reed2016,HRLQPU2026}, so the measured value of $\Nosc$ includes this suppression. Hamonic et~al.\ extracted a $1/f$ charge-noise amplitude of about 0.3~$\upmu$eV$^2$/Hz at 1~Hz at 1~K in their singlet-triplet unit cell, similar to values reported for other platforms at lower temperatures~\cite{Hamonic2025}. This comparison between devices is consistent with the milder case but does not determine $\beta$. Dial et~al.\ found that the echo coherence time of exchange oscillations in a GaAs singlet-triplet qubit fell roughly as $T^{-2}$ when the device was warmed above its base temperature of about 50~mK, and they noted that the origin of this dependence was unknown~\cite{Dial2013}. Connors et~al.\ observed only a weak temperature dependence of the high-frequency charge noise in a Si/SiGe singlet-triplet qubit~\cite{Connors2022}. Steinacker et~al.\ observed that the gate fidelity of their silicon devices degrades rapidly above a crossover near 1~K~\cite{Steinacker2026}. Whether exchange-only qubits at zero field show such a crossover is the question that experiment E2 of Sec.~\ref{sec-tests} addresses.

Idling at $J=0$ is not affected by thermal excitations in the present description. The dephasing time of 19.3~\us\ of an idle qubit~\cite{HRLQPU2026} is set by the hyperfine coupling to $^{29}$Si and $^{73}$Ge nuclei~\cite{Kerckhoff2021}, whose statistics are essentially independent of temperature in this range. A coupling of the quadrupolar $^{73}$Ge nuclei to fluctuating electric fields could give idle coherence a weak temperature dependence. Ref.~\cite{Kerckhoff2021} did not observe such a coupling, and experiment E5 of Sec.~\ref{sec-tests} can test for it. Dynamical decoupling extends idle coherence substantially, from 2 to 720~\us\ in the device of Ref.~\cite{Sun2024}. The leakage-protected idle point behaves differently, because it keeps exchange active and thereby exposes the qubit to charge noise. Figure~\ref{fig-gates}(d) shows the dephasing time $\tilde T_2^*$ obtained from Eq.~\eqref{eq-lpi}. At 150~mK it equals the 19.3~\us\ of an idle qubit at a gap of 30~MHz. This crossover depends on the noise of a given device. Broz et~al.\ observed that the protected idle point outperformed conventional idling for gaps below 60~MHz in their device, whose dephasing time with exchange switched off was about 0.85~\us~\cite{Broz2026LPI}. Their measured dephasing time also depends more weakly on the gap than our model predicts. It falls roughly as $E_g^{-0.4}$ at large gaps and reached 3.8~\us\ at 4.5~MHz, within a plateau between about 1 and 15~MHz that the authors attribute to dispersive hyperfine coupling~\cite{Broz2026LPI}. Our $1/E_g$ law assumes quasi-static exchange noise in proportion to $J$ and contains no hyperfine contribution, so the times in \figref{fig-gates}(d) are upper bounds at small gaps. At 1.5~K the crossover moves down to 9.6~MHz for $\beta=1$ and to 3.0~MHz for $\beta=2$. A gap of 5~MHz yields $\tilde T_2^*$ of 117~\us\ at 150~mK, and of 37 or 12~\us\ at 1.5~K. Such a gap is still several hundred times larger than the root-mean-square hyperfine coupling of about 12~kHz implied by $T_2^*=19.3$~\us, so it should continue to suppress leakage. At 1.5~K we recommend the leakage-protected idle point only with $E_g/h$ of a few megahertz, namely below about 5~MHz for $\beta=1$ and below about 3~MHz for $\beta=2$. Whether the protected point then improves on idling at $J=0$ depends on the hyperfine plateau observed in Ref.~\cite{Broz2026LPI}, which our model does not include.

\subsection{Combined error analysis}
\label{sec-res-budget}

\begin{figure*}[t]
\centering
\includegraphics[width=\textwidth]{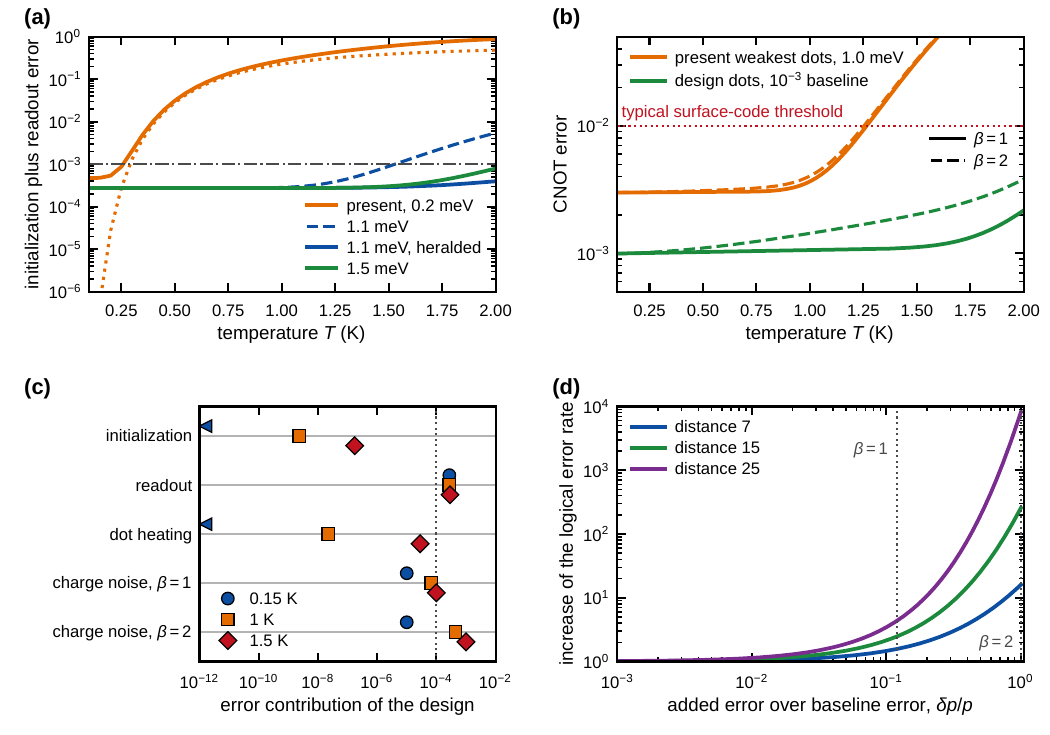}
\caption{Error contributions as a function of temperature. (a) Sum of initialization and readout errors. Orange denotes the present splitting of 0.2~meV, and the dotted orange line is its initialization part. Blue denotes the design with a 1.1~meV seed dot, with one heralding round (solid) and without heralding (dashed). Green denotes the design with a 1.5~meV seed dot without heralding. The dash-dotted line marks $10^{-3}$. (b) CNOT error for the weakest dots of present devices on HRL's present baseline of $3\times10^{-3}$, and for the design dots on a baseline of $10^{-3}$. Charge noise is included for $\beta=1$ (solid) and $\beta=2$ (dashed). The dotted line marks a typical surface-code threshold of 1\%. (c) Contributions of the design at 0.15, 1 and 1.5~K. They are heralded initialization with a 1.1~meV splitting, readout and thermal excitation of the dots per CNOT as well as the CNOT error due to charge noise for $\beta=1$ and $\beta=2$. Triangles at the left edge mark values below $10^{-12}$. (d) Factor of Eq.~\eqref{eq-penalty} by which the logical error rate of a surface code increases, shown as a function of the additional error relative to a baseline $p=10^{-3}$ for three code distances. Dotted lines mark the additional CNOT error of the design at 1.5~K.}
\label{fig-budget}
\end{figure*}

Figure~\ref{fig-budget} combines the individual contributions. The initialization and readout errors of present devices increase rapidly with temperature [\figref{fig-budget}(a)]. Within our model their sum is $4.8\times10^{-4}$ at 150~mK, $2.1\times10^{-3}$ at 0.3~K and $3.1\times10^{-2}$ at 0.5~K. Initialization is the dominant contribution above 0.3~K. The proposed design changes this behaviour qualitatively. The summed error at 1.5~K is $2.9\times10^{-4}$ with a 1.1~meV seed dot, one heralding round and the full sensor design. This is close to its value of $2.75\times10^{-4}$ at 150~mK. Without heralding the 1.1~meV dot gives $8.9\times10^{-4}$, and a 1.5~meV seed dot gives $3.0\times10^{-4}$ without heralding.

Figure~\ref{fig-budget}(b) shows the CNOT error. For the weakest dots of present devices on the present baseline of $3\times10^{-3}$, the error exceeds the threshold of 1\% near 1.25~K mainly because of thermal excitation of the dots. The design dots on a baseline of $10^{-3}$ reach $1.1\times10^{-3}$ at 1.5~K for $\beta=1$ and $2.0\times10^{-3}$ for $\beta=2$. Figure~\ref{fig-budget}(c) shows that at 1.5~K the design is limited by readout and by charge noise, while initialization and thermal excitation of the dots each contribute less than $3\times10^{-5}$.

Figure~\ref{fig-budget}(d) quantifies the effect of an additional CNOT error of $1.2\times10^{-4}$ on a surface code with a baseline error of $10^{-3}$ and a threshold of $10^{-2}$. For $\beta=1$ at 1.5~K the logical error rate of a distance-15 code increases by a factor of about 2.45, which is compensated by increasing the distance from 15 to 17 for either value of the threshold. For $\beta=2$ the additional error is about $10^{-3}$ and the logical error rate increases by a factor of about 275. The distance must then be increased from 15 to 23, or to 27 with the threshold of 0.57\% fitted in Ref.~\cite{Fowler2012}. At 1~K the corresponding factors are 1.55 for $\beta=1$ and 17.9 for $\beta=2$. For $\beta=1$ the cost of operation at 1.5~K is small, whereas for $\beta=2$ operation near 1~K is preferable until charge noise is reduced.

\subsection{Temperature and cryogenic power}
\label{sec-res-power}

\begin{figure*}[t]
\centering
\includegraphics[width=\textwidth]{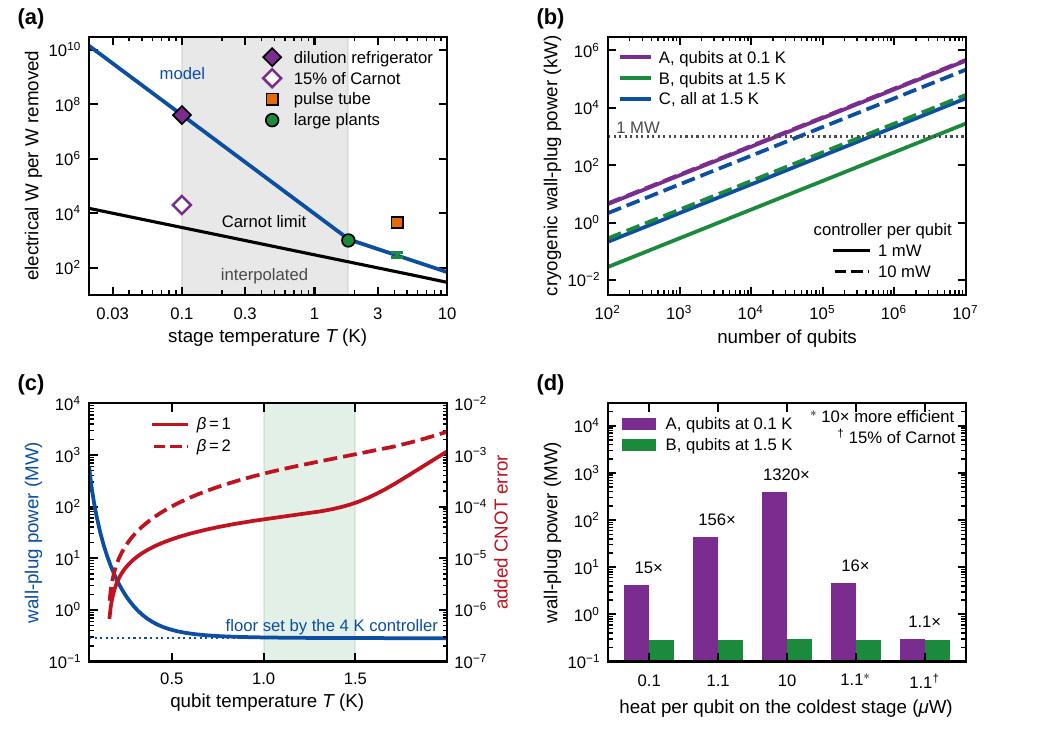}
\caption{Temperature and cryogenic power. (a) Electrical input power per watt of heat removed as a function of the stage temperature. The black line is the Carnot limit and the blue line is the model of Eq.~\eqref{eq-sp}, which is interpolated in the shaded range. The green bar at 4.2~K spans large plants, from 360 watts per watt to the value corresponding to 30\% of the Carnot efficiency~\cite{Parma2014}. The green point at 1.8~K is the large-plant value of about 1~kW per watt~\cite{Parma2014}. The orange square is a commercial pulse-tube cryocooler~\cite{Hao2022}. The filled diamond is a dilution refrigerator with a cooling power of 1~mW at 0.1~K~\cite{HRLQPU2026} and our estimated input power of 40~kW, and the open diamond is a dilution refrigerator at 15\% of the Carnot efficiency~\cite{Martin2022}. (b) Cryogenic wall-plug power as a function of the number of qubits for architectures A, B and C of Eq.~\eqref{eq-power} with a controller power of 1~mW (solid) or 10~mW (dashed) per qubit. (c) Power of architecture B for $10^6$ qubits as a function of the qubit temperature (left axis) together with the additional CNOT error of the design dots for $\beta=1$ (red solid) and $\beta=2$ (red dashed) on the right axis. The dotted line is the lower limit set by the 4~K controller, and the shaded band marks the window from 1 to 1.5~K. (d) Wall-plug power for $10^6$ qubits in architectures A and B for three values of the heat load that each qubit imposes on the coldest stage. The fourth pair of bars assumes a dilution refrigerator that is ten times more efficient than our estimate, and the fifth pair one that reaches 15\% of the Carnot efficiency. The numbers give the ratio of the powers of A and B.}
\label{fig-power}
\end{figure*}

Figure~\ref{fig-power}(a) shows the cost of heat removal. Our model gives 282 watts of electrical input power per watt of heat removed at 4.2~K, 1100 at 1.8~K, 2140 at 1.5~K and $4\times10^7$ at 0.1~K. With our estimate for present dilution refrigerators, moving the qubit stage from 0.1 to 1.5~K reduces the input power by a factor of about 19\,000 for every watt of heat that reaches this stage. A dilution refrigerator at 15\% of the Carnot efficiency would need about $2\times10^4$ watts per watt, and the factor would then be only about 10 to 15.

Figure~\ref{fig-power}(b) shows the consequences for a complete system. Consider $10^6$ qubits, each of which imposes a heat load of 1.1~\textmu W on the coldest stage and is served by a controller that dissipates 1~mW. Architecture A then requires 44.3~MW, architecture B requires 0.28~MW and architecture C requires 2.1~MW. With 10~mW per qubit these values become 47, 2.8 and 21~MW. The power of architecture A is dominated by the qubit stage. One million qubits impose a heat load of 1.1~W at 0.1~K, which would require about 1100 dilution refrigerators of present capacity. The power of architecture B is dominated by the controller at 4.2~K. Moving the controller to 1.5~K as in architecture C increases the power by a factor of 7.6. This choice is justified only if the wiring between the 4.2~K and 1.5~K stages becomes the limiting factor.

Figure~\ref{fig-power}(c) shows the power of architecture B as a function of the qubit temperature. The power decreases steeply up to about 0.7~K, where it is within 14\% of the lower limit set by the controller. Above this temperature the heat load of the qubits contributes little to the total power, whereas the thermally activated errors continue to increase. The window from 1 to 1.5~K combines three advantages. The power is close to its lower limit and the additional errors are small for $\beta=1$. The stage can be cooled with pumped helium-4 without helium-3 or a dilution refrigerator~\cite{Pobell2007,Yang2020}.

The magnitude of the saving depends on the heat load $q$ that each qubit imposes on the coldest stage and on the efficiency of the dilution refrigerator, as shown in \figref{fig-power}(d). Architecture A requires 4.3, 44.3 and 400~MW for $q=0.1$, 1.1 and 10~\textmu W per qubit. Architecture B requires between 0.28 and 0.30~MW in all three cases. The ratios of the two powers are 15, 156 and 1320. A dilution refrigerator that is ten times more efficient than our estimate would reduce the ratio at 1.1~\textmu W to 16. At 15\% of the Carnot efficiency the ratio would fall to 1.07, because the controller at 4.2~K then dominates both architectures. With present refrigerators the saving therefore ranges from a factor of about 15 for a very small heat load per qubit to more than 1000 for a large one, and it would largely disappear if dilution refrigerators approached the idealized efficiency. The number of refrigerators is a separate matter. Even for the smallest heat load $10^6$ qubits place 0.1~W on the coldest stage, which a 1.5~K stage removes easily but which would occupy a hundred dilution refrigerators of present capacity. Operation at 1.5~K also allows the readout amplifiers to be placed on the qubit stage, since an additional heat load of 10~\textmu W per qubit at 1.5~K changes the total power of architecture B by less than 10\%.
\section{A 1.5 K exchange-only module}
\label{sec-module}

\begin{figure*}[t]
\centering
\includegraphics[width=\textwidth]{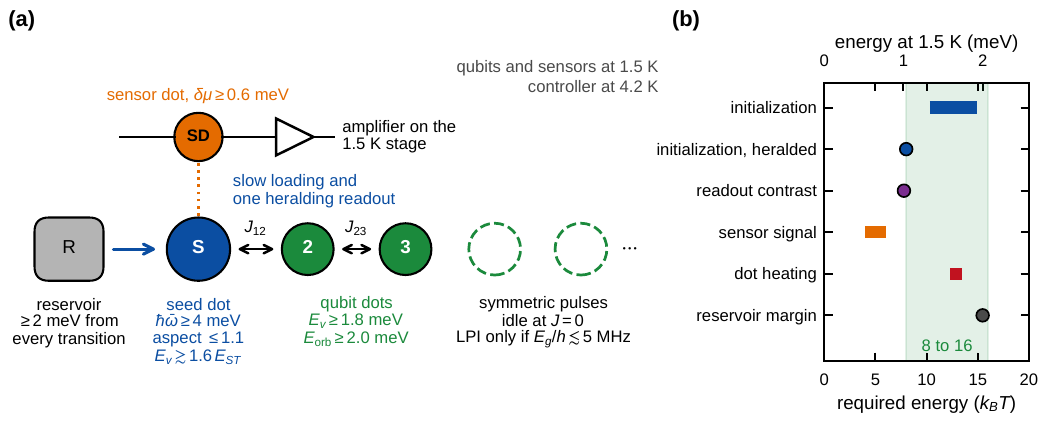}
\caption{The proposed 1.5~K module. (a) An exchange-only qubit formed by a seed dot S and two qubit dots. The qubit is adjacent to a reservoir R and a sensor dot SD, and further qubits follow to the right. The seed dot is small and circular so that its two-electron singlet-triplet splitting is large. The singlet is loaded slowly from the reservoir and verified by one heralding readout. The sensor is strongly coupled to the seed dot and is connected to an amplifier on the 1.5~K stage. All qubit dots have large valley and orbital excitation energies. Exchange pulses are symmetric and idle qubits are kept at $J=0$. (b) The thermal-margin rule of Eq.~\eqref{eq-rule} and Table~\ref{tab-margin} in units of $\kT$, with the corresponding energy at 1.5~K on the top axis. Bars span the range of each requirement, and the shaded band marks 8 to 16~$\kT$. The sensor level shift is a signal amplitude and not a protecting excitation energy, and its requirement is lower.}
\label{fig-module}
\end{figure*}

We now translate the results of Sec.~\ref{sec-results} into a device design. The guiding principle is to retain HRL's architecture and to modify only those elements whose performance degrades at elevated temperature. Figure~\ref{fig-module}(a) shows the resulting module, and Table~\ref{tab-design} lists its design rules. Each rule is an application of the thermal-margin rule to one function of the qubit, and \figref{fig-module}(b) displays all of them on a common scale.

The most important modification is a seed dot at each readout station, which is the dot in which the singlet is loaded and read. It must be small and nearly circular with a mean confinement energy of at least 4~meV and an aspect ratio of at most 1.1. Its singlet-triplet splitting then reaches about 1.1~meV, provided that its valley splitting exceeds about 1.8~meV. A mean confinement energy of 5~meV yields a splitting of at least 1.5~meV and makes heralding optional, but it raises the required valley splitting to about 2.4~meV. The other dots of the array need not be as small, because their two-electron splitting does not enter any operation. They still require large valley and orbital excitation energies of at least 1.8 and 2.0~meV so that the electrons are not thermally excited during gates. The singlet is loaded with a slow exit from the loading window and is verified by one heralding readout. The charge sensor is designed such that its level shifts by at least 0.6~meV when the readout electron moves. This requires a sensor dot with a charging energy of at least 3~meV, and the amplifier is placed on the 1.5~K stage. The reservoir electrochemical potentials are kept at least 2~meV away from every charge transition that is used during operation. Gates use symmetric exchange pulses. Idle qubits are kept at $J=0$, and the leakage-protected point is used only with a gap of a few megahertz. The qubits and sensors are operated at 1.5~K in a pumped helium-4 stage and the controller remains at 4.2~K, which corresponds to architecture B.

\begin{table*}[t]
\caption{Design rules for a 1.5~K exchange-only module. The margin column gives the protecting energy in units of $\kT$ at 1.5~K, and the error column gives the model value at 1.5~K.}
\label{tab-design}
\begin{ruledtabular}
\begin{tabular}{L{2.6cm}L{6.4cm}L{2.5cm}L{3.3cm}l}
Element & Rule & Margin at 1.5 K & Error at 1.5 K & Section \\
\hline
Seed dot & $\hbar\bar\omega\ge4$~meV (5~meV preferred), aspect ratio at most 1.1, valley splitting $\Ev\gtrsim1.6\,\EST$, plunger radius about 0.8 times the depth of the quantum well & $\EST\approx8.5\,\kT$ ($\ge11.6\,\kT$) & see initialization & \ref{sec-res-gap} \\
Loading & exit speed $v\le0.1\,\Gamma\kT$, which means at least ten tunnelling times per $\kT$ of ramp & & excess error below 11\% & \ref{sec-res-prep} \\
Heralding & one readout round before use & & $1.8\times10^{-7}$ & \ref{sec-res-prep} \\
Sensor and amplifier & $\delta\mu\ge0.6$~meV, sensor charging energy $\ge3$~meV, amplifier noise of about 30~fA$/\sqrt{\rm Hz}$ at 1.5~K & $\delta\mu\ge4.6\,\kT$ & readout $2.9\times10^{-4}$ & \ref{sec-res-readout} \\
Qubit dots & $\Ev\ge1.8$~meV, $\Eorb\ge2.0$~meV & $\ge13.9\,\kT$ & $2.8\times10^{-5}$ per CNOT & \ref{sec-res-gates} \\
Reservoirs & electrochemical potential at least 2~meV from every transition used in operation & $\ge15.5\,\kT$ & $2\times10^{-7}$ per operation & \ref{sec-rule} \\
Pulses and idling & symmetric exchange, idle at $J=0$, leakage-protected idle only with $E_g/h$ below 3 to 5~MHz & & $\tilde T_2^*\ge12$~\us\ & \ref{sec-res-gates} \\
Charge noise & no design rule yet, $\beta$ to be measured & & $10^{-4}$ ($\beta=1$) to $10^{-3}$ ($\beta=2$) & \ref{sec-res-gates} \\
Cryostat & qubits and sensors at 1.5~K in pumped helium-4, controller at 4.2~K & & 0.28 MW for $10^6$ qubits & \ref{sec-res-power} \\
\end{tabular}
\end{ruledtabular}
\end{table*}

Within our models and with these rules the module reaches a combined initialization and readout error of $2.9\times10^{-4}$ and an additional CNOT error of about $1.2\times10^{-4}$ at 1.5~K for $\beta=1$. These values are close to those of the same design at 150~mK. The main risk is charge noise. For $\beta=2$ the additional CNOT error at 1.5~K is about $10^{-3}$, and the module should then be operated near 1~K until charge noise is reduced.

Most of these rules call for properties that have already been demonstrated individually. HRL's processor has valley splittings above 1~meV and orbital excitation energies of 1 to 2~meV~\cite{HRLQPU2026}. Germanium in the quantum well or engineered interfaces raise the average valley splitting in other heterostructures~\cite{McJunkin2022,PaqueletWuetz2022,Marcks2025,Stehouwer2025}. Pauli spin blockade readout has been used at and above 1~K~\cite{Petit2020,Yang2020,Huang2024}, and parity readout has exceeded a single-shot fidelity of 99.9\% at 0.5~K~\cite{Niegemann2022}. Charge sensors have been designed for operation above 1~K~\cite{Huang2021}, and the spin parity of two donor electrons has been read out in a single shot at 3.7~K~\cite{Geng2025}. A singlet-triplet unit cell with two-electron exchange has been operated up to 1~K~\cite{Hamonic2025}. The new element is the combination of these properties and in particular the small and nearly circular seed dot. Its confinement energy is three to five times larger than that of present dots, and \figref{fig-gap}(d) together with Eq.~\eqref{eq-hwmax} shows that such a confinement is attainable with a plunger gate of matched size above a shallow quantum well.

Operation near 1~K is a natural intermediate step, and it lies inside the range of optimal operating temperatures that Steinacker et~al.\ obtained for present silicon spin qubits~\cite{Steinacker2026}. At 1~K the energy requirements are lower by one third than at 1.5~K. A splitting of 0.89~meV is sufficient for an initialization error of $10^{-4}$ without heralding, and a circular dot reaches this splitting at a confinement energy of about 3~meV. The seed dot then needs a valley splitting of about 1.4~meV. The lowest valley or orbital excitation energy of the qubit dots must exceed 1.06 to 1.16~meV, a value that HRL's dots already approach. The additional CNOT error due to charge noise is $5.7\times10^{-5}$ for $\beta=1$ and $4.3\times10^{-4}$ for $\beta=2$. The power of architecture B at 1~K is within 3\% of its value at 1.5~K. A demonstration at 1~K can also be performed in an existing dilution refrigerator operated at elevated temperature as in Refs.~\cite{Huang2024,Hamonic2025}, so most of our predictions can be tested without new cryogenic infrastructure.

\section{Proposed experiments on existing hardware}
\label{sec-tests}

\begin{table*}[t]
\caption{Experiments that test the predictions of this work, listed in order of increasing effort. All experiments except E6 can be performed on existing devices.}
\label{tab-tests}
\begin{ruledtabular}
\begin{tabular}{L{0.6cm}L{4.4cm}L{7.2cm}L{3.4cm}}
 & Experiment & Prediction & Quantity determined \\
\hline
E1 & Initialization error as a function of the dwell point and the exit time, at base temperature & A fast exit from a dwell at the centre of the window adds about $\tfrac32 e^{-\delta w/\kT}$. For slow exits the error follows $\epsilon_{\rm eq}/(1-v/\Gamma\kT)$, so the excess stays below 11\% for $v\le0.1\,\Gamma\kT$ & whether the non-equilibrium term contributes to present initialization errors \\
E2 & $\Nosc$ as a function of temperature from 0.15 to 1.5~K & $\Nosc\propto T^{-\beta/2}$, for example 261 ($\beta=1$) or 101 ($\beta=2$) at 1~K & the charge-noise exponent $\beta$ \\
E3 & Initialization and readout as a function of temperature & The contrast follows $\tanh(\EST/4\kT)$. The window edges broaden with a width of $3.53\,\kT$ in the derivative of the charge signal. For present devices the summed error increases above its base value by about $1.6\times10^{-3}$ at 0.3~K and $3\times10^{-2}$ at 0.5~K & the charge-sector laws of Secs.~\ref{sec-res-prep} and \ref{sec-res-readout} \\
E4 & Blind randomized benchmarking~\cite{Andrews2019} as a function of temperature & Thermal excitation of the dots is activated with an activation energy equal to the lowest valley or orbital excitation energy. Charge noise follows a power law & the dominant gate error at elevated temperature \\
E5 & Idle coherence and the leakage-protected point as a function of temperature & $T_2^*$ at $J=0$ is independent of temperature. $\tilde T_2^*$ at the protected point decreases with $E_g$ and as $T^{-\beta/2}$ & the idle strategy at elevated temperature \\
E6 & Seed-dot test structures with $\hbar\bar\omega$ of 4 to 5~meV & $\EST$ of 1.1 to 1.5~meV for an aspect ratio of at most 1.1 and $\Ev\gtrsim1.6\,\EST$, following \figref{fig-gap}(d) & the feasibility of the seed dot \\
\end{tabular}
\end{ruledtabular}
\end{table*}

The predictions of this work can be tested on existing hardware, and Table~\ref{tab-tests} lists six experiments in order of increasing effort. The first experiment requires no change of temperature. A measurement of the initialization error as a function of the dwell point within the loading window and of the exit time directly tests the non-equilibrium term of Eq.~\eqref{eq-fast} and the slow-exit law of Eq.~\eqref{eq-slow}. If this term contributes to the unexplained part of the present SPAM error~\cite{Blumoff2022}, the experiment would both identify and remove it.

The second experiment is the most important one for the present proposal. A measurement of the exchange quality factor $\Nosc$ between 150~mK and 1.5~K on an existing exchange-only device determines the exponent $\beta$ directly, and this single number decides whether the additional CNOT error at 1.5~K is close to $10^{-4}$ or close to $10^{-3}$. The zero-field method of Stemp et~al., which records exchange oscillations and the residual exchange at idle points without micromagnets~\cite{Stemp2026}, could also serve for such a temperature sweep. The third experiment measures initialization and readout as a function of temperature and tests the two contrast laws. The thermal broadening of the window edges provides a direct signature. For a Fermi edge the derivative of the charge signal has a full width at half maximum of $2\ln(3+2\sqrt2)\,\kT\approx3.53\,\kT$, which is 0.46~meV at 1.5~K. The fourth experiment uses blind randomized benchmarking~\cite{Andrews2019} as a function of temperature. Thermal excitation of the dots should appear as an activated contribution whose activation energy equals the lowest valley or orbital excitation energy, whereas charge noise should follow a power law in temperature. The fifth experiment verifies that the idle coherence at $J=0$ is independent of temperature and measures how the coherence at the leakage-protected point degrades. The sixth experiment requires new test structures, namely small circular dots with confinement energies of 4 to 5~meV. Their singlet-triplet splittings can be measured by spin blockade spectroscopy~\cite{Jones2019} or by detuning-axis pulsed spectroscopy~\cite{Chen2021}. This method has recently resolved valley splittings of about 0.12~meV at electron temperatures up to about 0.7~K and is suited to screening in high-throughput cryostats~\cite{Nasseraddin2026}.

These experiments suggest a joint research program. HRL's processors and test structures are the natural platform for experiments E1 to E5. The seed dots of E6 could be laid out in HRL's single-layer gate stack with dot-shaped gates, whose layouts and plunger diameters can be changed independently~\cite{HaW2022,HRLQPU2026}. Whether plungers small enough for a confinement energy of 4 to 5~meV can be made in this stack remains to be tested. Groups that measure charge noise as a function of temperature~\cite{Connors2019,Connors2022}, valley splittings at elevated temperature~\cite{Nasseraddin2026} and the statistics of valley splitting across arrays~\cite{PaqueletWuetz2022,Marcks2025} provide complementary expertise. So do groups that model few-carrier dots~\cite{Ercan2021,Ercan2022,AbadilloUriel2021} and groups that have operated single-spin qubits at elevated temperature~\cite{Petit2020,Yang2020,Huang2024,Camenzind2022}. We would be glad to contribute the modelling side of such a program, including electrostatic and configuration-interaction design of seed dots for a given gate stack and the analysis of temperature sweeps.

\section{Discussion}
\label{sec-discussion}

The present analysis rests on minimal models, which have the following limitations. The prefactor of the non-equilibrium initialization term depends on the tunnelling rates into the different final states, which we have taken to be equal. Our charge sensor is a single resonant level, whereas practical sensors are single-electron transistors read out by radio-frequency reflectometry or dispersive gate sensors~\cite{GonzalezZalba2021,Hamonic2025}. Their signal also decreases with temperature as the Coulomb peak broadens, so that the $\tanh(\delta\mu/4\kT)$ law should remain a useful guide even though the noise model would differ. Thermal excitation of the dots is described by the single parameter $\eta$, and a microscopic treatment along the lines of Brooks et~al.~\cite{Brooks2024} would replace it. Charge noise enters through a single exponent $\beta$, which has not yet been measured for exchange-only devices. We also hold the measured CNOT baselines of $3\times10^{-3}$ and $10^{-3}$ fixed and scale only the quasi-static charge-noise contribution with temperature. If part of the measured CNOT error is caused by charge noise at higher frequencies or by noise-induced leakage, the temperature penalty would be larger. The model of the leakage-protected idle point assumes quasi-static exchange noise in proportion to $J$ and does not reproduce the weaker gap dependence measured by Broz et~al.~\cite{Broz2026LPI}. Equation~\eqref{eq-cap} neglects valley-orbit mixing caused by interface disorder, which can reshape the two-electron spectrum~\cite{Ercan2021,Ercan2022}. Gate pulses and amplifiers dissipate power on the chip, which may raise the electron temperature above the temperature of the cryogenic stage. The valley splitting varies from dot to dot~\cite{PaqueletWuetz2022,Marcks2025}, so that in a large array the dot with the smallest valley splitting determines whether the design rule is met. The electrostatic bound of Eq.~\eqref{eq-hwmax} neglects neighbouring gates. Finally, the power model assumes the efficiency of large helium plants above 1.5~K and our estimate for present dilution refrigerators. A dilution refrigerator at 15\% of the Carnot efficiency would reduce the saving per watt of a 1.5~K stage to a factor of about 10 to 15, and the case for operation at 1.5~K would then rest mainly on the cooling capacity of the stage and on the wiring. The charge-noise exponent $\beta$ and the efficiency of dilution refrigerators remain the main open questions. The other limitations enter through the logarithm in Eq.~\eqref{eq-rule} or change numerical values by a moderate factor, and they do not alter the main conclusions.

Single-spin qubits face a different constraint at elevated temperature. A single-spin qubit at 1.5~K requires a Zeeman splitting well above $\kT$ to be initialized by thermalization alone. For a $g$-factor close to 2, a splitting of 10~$\kT$ at 1.5~K requires a magnetic field of about 11~T and a qubit frequency near 300~GHz. The alternatives are initialization by measurement and entropy transfer~\cite{Huang2024} and the loading of a two-electron singlet~\cite{Yang2020,Petit2020}. Singlet loading is protected by the singlet-triplet splitting and therefore faces the same requirement as the seed dot of this work, so the design rules derived here apply to it as well. Exchange-only qubits avoid the Zeeman constraint because their information is not stored in an energy splitting. All energies on which thermal excitations act are charge-sector energies, and these can be increased by reducing the size of the dots and by engineering the heterostructure. For this reason a zero-field exchange-only qubit can in principle operate at 1.5~K with the same error as at 150~mK.

Operation at 4~K would be even more attractive, but the thermal-margin rule makes it very demanding. It would require two-electron splittings of 3.6 to 5.1~meV, valley and orbital excitation energies above about 4.5 to 5~meV and confinement energies of about 8 to 10.6~meV. These values are beyond the reach of present Si/SiGe technology. The temperature range from 1 to 1.5~K is consequently the most favourable operating window. It eliminates the need for dilution refrigeration, and apart from the singlet-triplet splitting of the seed dot it requires charge-sector energies that the best present devices nearly reach.

The thermal-margin rule is not restricted to exchange-only qubits. Every operation that uses charge to protect or to detect a spin state obeys the same logarithmic rule. Examples are loading from a reservoir, Pauli spin blockade readout and shuttling between dots. The rule, the slow-exit law and the readout laws derived here are thus applicable beyond the specific design proposed in this work.

\section{Conclusion}
\label{sec-conclusion}

We have proposed exchange-only spin qubits in silicon that operate at 1.5~K and zero magnetic field. At zero field the spin sector of such a qubit is thermally inert to a very good approximation, and heat acts on the encoded information only through the charge sector. Every charge excitation energy that separates a correct state from an erroneous one must then exceed about 8 to 16~$\kT$, which is 1 to 2~meV at 1.5~K. The smallest such energy in present devices is the two-electron singlet-triplet splitting of the readout dot. Numerically exact calculations trace its small value to Coulomb correlation. They show that a small and nearly circular seed dot with a confinement energy of 4 to 5~meV and an aspect ratio of at most 1.1 raises it from 0.2~meV to between 1.1 and 1.5~meV, provided that the valley splitting of the dot exceeds about 1.6 times this value. We identified a non-equilibrium initialization error that depends on how fast the gate voltages leave the loading window, and we derived a closed-form slow-exit law that shows how to suppress it. Simple analytic laws describe how the readout contrast and the sensor signal decrease with temperature. A seed dot and a strongly coupled sensor together with one heralding round and dots with large valley and orbital excitation energies allow a 1.5~K module to keep its initialization and readout error at the base-temperature value. The additional CNOT error is about $10^{-4}$ if the charge-noise power increases linearly with temperature and about $10^{-3}$ if it increases quadratically. With present dilution refrigerators the cryogenic power for a million qubits decreases by a factor between 15 and more than 1000 depending on the heat load per qubit, although much of this saving would vanish if dilution refrigerators approached their idealized efficiency. Of the six proposed experiments five can run on existing devices, and the measurement of $\Nosc$ as a function of temperature should come first.

\begin{acknowledgments}
The author gratefully acknowledges financial support from the National Quantum Mission (NQM) of the Department of Science and Technology (DST), Government of India, through Grant No. DST/QTC/NQM/QC/2024/1. The author acknowledges the use of Claude (Anthropic) for help with literature review, numerical checks and manuscript preparation.
\end{acknowledgments}


%

\clearpage
\onecolumngrid
\begin{center}
{\large\bfseries Supplemental Material for\\[2pt] ``Hot exchange-only spin qubits in silicon at 1.5 kelvin and zero magnetic field''}
\end{center}
\vspace{6pt}
\twocolumngrid

\setcounter{section}{0}
\setcounter{figure}{0}
\setcounter{table}{0}
\setcounter{equation}{0}
\renewcommand{\thesection}{S\arabic{section}}
\renewcommand{\thesubsection}{\thesection.\Alph{subsection}}
\renewcommand{\thefigure}{S\arabic{figure}}
\renewcommand{\thetable}{S\arabic{table}}
\renewcommand{\theequation}{S\arabic{equation}}
\makeatletter
\renewcommand{\p@subsection}{}
\makeatother

This Supplemental Material (SM) contains the derivations, numerical methods and parameters that underlie the main text. Equations, figures and tables of the SM carry the prefix S. Equation numbers without this prefix refer to the main text. Table~\ref{tab-s1} lists all model parameters.

\begin{table}[t]
\caption{Model parameters.}
\label{tab-s1}
\begin{ruledtabular}
\begin{tabular}{L{4.6cm}L{3.4cm}}
Parameter & Value \\
\hline
Effective mass $m^*$, dielectric constant $\epsilon_r$ & $0.19\,m_0$, 11.7 \\
Effective well thickness $\zeta$ & 1.5 nm \\
Gate distance $d$ for screening & 20 or 30 nm \\
Grid points of the radial solver & 6000 \\
Grid spacing of the two-dimensional solver & 0.05 (relative units) \\
Triplet degeneracy $g_T$ & 3 (6 for a circular orbital-limited dot) \\
Tunnelling rate $\Gamma$ & $5\times10^{7}$ s$^{-1}$ ($1/\Gamma=20$ ns) \\
Dwell time, final hold & 2 \us, $40/\Gamma$ \\
Ramp end margin & $\max(12\,\kT,0.3~{\rm meV})$ \\
Sensor level width $\gamma$, Fano factor $F$ & 10 \ueV, 0.5 \\
Sensor level shift $\delta\mu$, largest bias $V_{\max}$ & 0.15 meV and 0.3 mV (present), 0.6 meV and 1 mV (strong) \\
Amplifier current noise & 100 or 30 fA$/\sqrt{\rm Hz}$ \\
Charge switching time $\tau_c$ & 5 ns \\
$T_{1,0}$, $\Gamma_{TS}$ & 1 ms, $10^5$ s$^{-1}$ \\
Readout error floor & $2\times10^{-4}$ \\
Shortest integration time & 0.3 \us \\
$\Nosc(T_0)$, $T_0$ & 674, 150 mK \\
$\epsilon_{\rm cn}(T_0)$ & $10^{-5}$ \\
Temperature exponent $\beta$ & 1 (central) or 2 (pessimistic) \\
Pulses per CNOT $N_p$, error probability $\eta$ & 37, 0.3 (0.1 to 1) \\
Orbital states counted in $n(T)$ & 2 \\
Reference $T_2^*$ at $J=0$ & 19.3 \us \\
Fraction of Carnot efficiency $f$ at 4.2 and 1.8 K & 0.25, 0.15 \\
Dilution refrigerator, our estimate & 40 kW per mW at 0.1 K \\
Idealized dilution refrigerator & 15\% of Carnot, 20 W per mW at 0.1 K \\
Heat load per qubit $q$ & 1.1 \textmu W (0.1 to 10) \\
Controller power per qubit $p_c$ & 1 or 10 mW \\
Surface code $p$, $p_{\rm th}$ & $10^{-3}$, $10^{-2}$ or 0.57\% \\
\end{tabular}
\end{ruledtabular}
\end{table}

\section{Two electrons in one dot}
\label{sm-gap}

\subsection{Separation of the centre-of-mass motion}

For the harmonic Hamiltonian of Eq.~\eqref{eq-h2} we introduce the centre-of-mass coordinate $\mathbf{R}=(\mathbf{r}_1+\mathbf{r}_2)/2$ and the relative coordinate $\mathbf{r}=\mathbf{r}_1-\mathbf{r}_2$. The total mass is $2m^*$ and the reduced mass is $\mu=m^*/2$. Because $x_1^2+x_2^2=2X^2+x^2/2$ and similarly for $y$, the Hamiltonian separates exactly into
\begin{equation}
\begin{split}
H={}&\left[\frac{\mathbf{P}^2}{4m^*}+m^*\left(\omega_x^2X^2+\omega_y^2Y^2\right)\right]\\
&+\left[\frac{\mathbf{p}^2}{m^*}+\frac{m^*}{4}\left(\omega_x^2x^2+\omega_y^2y^2\right)+V(r)\right].
\end{split}
\label{eq-s-sep}
\end{equation}
The first bracket describes an oscillator with the same frequencies as the dot. Its ground state is identical for the singlet and the triplet and does not contribute to the splitting. The spin state determines the symmetry of the relative wave function. Exchange of the two electrons maps $\mathbf{r}\to-\mathbf{r}$, so that the spin singlet requires an even relative wave function and the triplet an odd one.

\subsection{Units and the radial equation}

For a circular dot with $\omega_x=\omega_y=\omega$, the oscillator length of the relative motion is $\ell_r=\sqrt{\hbar/\mu\omega}=\sqrt2\,\ell_0$. In units of $\hbar\omega$ and with $\rho=r/\ell_r$, the relative Hamiltonian becomes $-\frac12\nabla_\rho^2+\frac12\rho^2+\lambda_r/\rho$. The Coulomb coefficient is
\begin{equation}
\lambda_r=\frac{e^2}{\epsilon_r\ell_r\hbar\omega}=\frac{\ell_0}{\sqrt2\,a_B^*}=\frac{\lambda}{\sqrt2},
\label{eq-s-lamr}
\end{equation}
where we used $e^2/\epsilon_r=\hbar^2/(m^*a_B^*)$ and $\hbar\omega=\hbar^2/(m^*\ell_0^2)$. Writing the wave function as $e^{im\phi}u(\rho)$ yields Eq.~\eqref{eq-radial}. The singlet has even $m$ and the triplet odd $m$, and in both cases the lowest state has the smallest $|m|$. For silicon, $a_B^*=(\epsilon_r/m^*)\,a_0=3.259$~nm and the effective Rydberg energy is $13.606~{\rm eV}\times m^*/\epsilon_r^2=18.88$~meV. With $\ell_0=20.03~{\rm nm}\times(1~{\rm meV}/\hbar\omega)^{1/2}$ this gives Eq.~\eqref{eq-lambda}.

\subsection{Limiting cases and exact solutions}

Without interaction the radial ground states are $u_0\propto e^{-\rho^2/2}$ for $m=0$ and $u_1\propto\rho\,e^{-\rho^2/2}$ for $m=1$, with $\varepsilon=1$ and 2. First-order perturbation theory requires $\langle1/\rho\rangle$, which equals $\sqrt\pi$ for $m=0$ and $\sqrt\pi/2$ for $m=1$. The splitting is therefore $1+\lambda_r\sqrt\pi/2-\lambda_r\sqrt\pi=1-\lambda\sqrt{\pi/8}$, which is the first line of Eq.~\eqref{eq-limits}. For strong repulsion the two electrons localize at the minimum $\rho_0$ of $\frac12\rho^2+\lambda_r/\rho$, which is $\rho_0=\lambda_r^{1/3}$. The angular motion then costs $m^2/2\rho_0^2$. The splitting between $m=1$ and $m=0$ is thus $1/(2\lambda_r^{2/3})$, which is the second line of Eq.~\eqref{eq-limits}. The two-electron problem in a harmonic potential has exact solutions at special values of the interaction strength~\cite{Taut1993,Taut1994}. Inserting $u\propto\rho^{|m|}(1+a\rho)\,e^{-\rho^2/2}$ into Eq.~\eqref{eq-radial} shows that in our two-dimensional units the $m=0$ state has $\varepsilon=2$ at $\lambda_r=1/\sqrt2$ with $a=2\lambda_r$, and the $m=1$ state has $\varepsilon=3$ at $\lambda_r=\sqrt{3/2}$ with $a=2\lambda_r/3$. We use these two solutions to verify the numerical solver.

\subsection{Interaction models}

The point-charge model uses the interaction $\lambda_r/\rho$. A quantum well of finite width distributes the charge across the well and removes the divergence at $\rho=0$. We model this effect by $\lambda_r/\sqrt{\rho^2+\zeta_r^2}$ with an effective thickness $\zeta=1.5$~nm, which is a common form of a softened Coulomb interaction. A metal gate at a distance $d$ from the electrons acts as a grounded plane. Each electron then interacts with the image of the other electron at a distance $\sqrt{r^2+(2d)^2}$, which subtracts $\lambda_r/\sqrt{\rho^2+D_r^2}$ with $D_r=2d/\ell_r$. The interaction of each electron with its own image does not depend on $r$ and cancels in the splitting. Equation~\eqref{eq-vsoft} combines both effects. The finite thickness increases the splitting by 0.4\% at $\hbar\omega=1$~meV and by 5.4\% at 5~meV. A gate at 30~nm increases it by 13\% at 1~meV and 4.9\% at 2~meV but only by 1.6\% at 4~meV and 1.1\% at 5~meV.

\subsection{Numerical methods}

We solve Eq.~\eqref{eq-radial} on a staggered grid of $N$ points between 0 and $\rho_{\max}=9+2.5\lambda_r^{1/3}$. The radial operator is discretized in the flux form $-(1/2\rho)\,d/d\rho\,(\rho\,du/d\rho)$, which yields a symmetric matrix after a diagonal rescaling. The resulting tridiagonal eigenvalue problem is solved directly. The error decreases as $N^{-2}$ [\figref{fig-s1}(a)], and for $N=6000$ the error in $\varepsilon$ is below $10^{-6}$ for both exact test cases. For anisotropic dots we discretize the relative motion on a two-dimensional grid with spacing 0.05 in units of the relative oscillator length along the axis of weaker confinement. The parity of the wave function along $x$ and $y$ reduces the grid to one quadrant. The lowest state that is even along both axes is the singlet, and the lowest state that is odd along the axis of weaker confinement is the triplet. The eigenvalues are obtained by shift-invert iteration. For circular dots the two solvers agree to within 0.02\% between 1 and 8~meV [\figref{fig-s1}(b)].

\subsection{Material parameters}

\begin{figure*}[t]
\centering
\includegraphics[width=\textwidth]{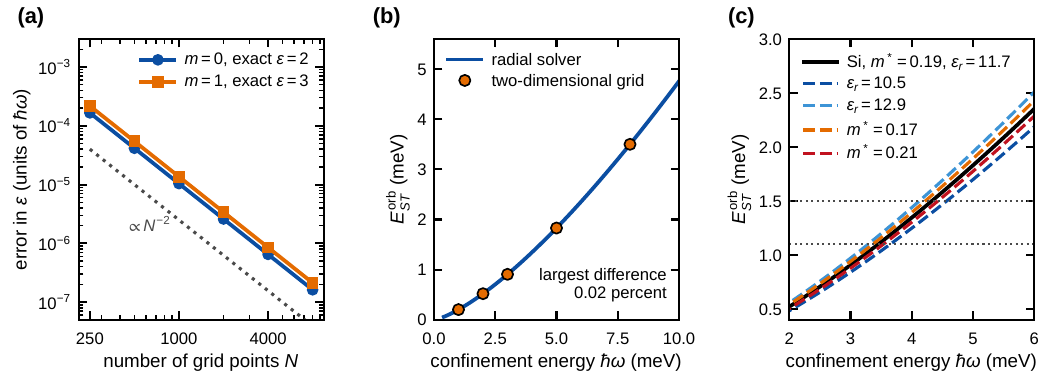}
\caption{Verification of the two-electron solver. (a) Error of the radial solver with respect to the exact solutions for $m=0$ and $m=1$ as a function of the number of grid points. (b) Orbital singlet-triplet splitting of a circular dot from the radial solver (line) and from the two-dimensional grid solver (points). (c) Orbital splitting for different dielectric constants and effective masses. Dotted lines mark 1.1 and 1.5~meV.}
\label{fig-s1}
\end{figure*}

Figure~\ref{fig-s1}(c) shows the splitting for $\epsilon_r=10.5$ and 12.9 and for $m^*=0.17\,m_0$ and $0.21\,m_0$. The confinement energy required for a splitting of 1.5~meV is 4.57, 4.12, 4.22 and 4.43~meV in these four cases and 4.33~meV for our standard parameters. The confinement energy required for 0.89~meV is 3.13, 2.82, 2.88 and 3.03~meV in the same cases and 2.96~meV for the standard parameters. A smaller dielectric constant or a larger effective mass increases the relative strength of the Coulomb interaction and therefore requires a slightly smaller dot.

\subsection{Valley excitations}

When the valley splitting $\Ev$ is smaller than the orbital splitting, the lowest triplet places the two electrons in the two valley states of the same orbital. When valley-orbit coupling is weak, configuration-interaction calculations place its excitation energy close to $\Ev$, because the valley triplet has nearly the same charge distribution as the singlet and the Coulomb interaction therefore changes both almost equally~\cite{Ercan2021,Ercan2022}. Near an interface step valley-orbit mixing can make it much smaller than $\Ev$~\cite{Ercan2021,Ercan2022}. Dodson et~al.\ measured the valley triplet well below $\Ev$ over their whole range of parameters, and the example values of 33.4 and 53.2~\ueV\ that they report give a ratio of 0.63~\cite{Dodson2022}. Equation~\eqref{eq-cap} is therefore an upper bound. With this ratio a seed dot requires $\Ev\gtrsim\EST/0.63\approx1.6\,\EST$ to keep the valley triplet above the target splitting. The valley triplet also consists of three spin states, so that $g_T=3$ holds in this case as well.

\section{Confinement produced by a single gate}
\label{sm-electrostatics}

\begin{figure*}[t]
\centering
\includegraphics[width=\textwidth]{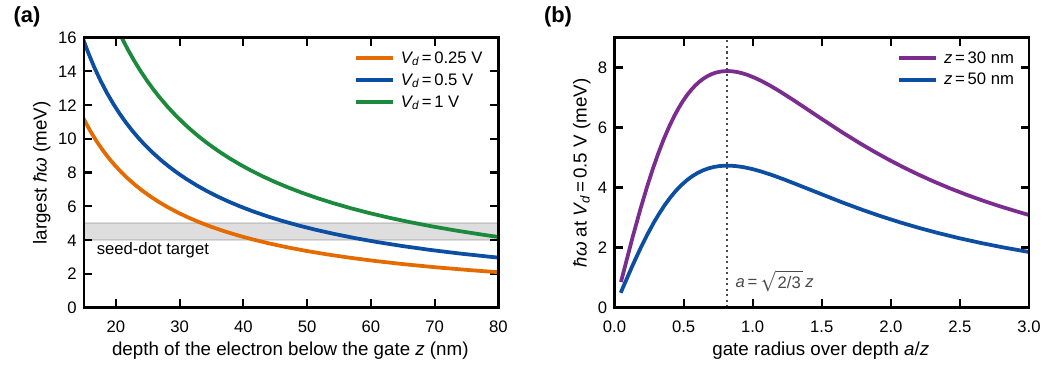}
\caption{Confinement produced by a single disc-shaped gate. (a) Largest confinement energy of Eq.~\eqref{eq-hwmax} as a function of the depth of the electrons for three gate voltages. The grey band marks the seed-dot target of 4 to 5~meV. (b) Confinement energy at $V_d=0.5$~V as a function of the ratio of gate radius to depth, with the optimum at $a=\sqrt{2/3}\,z$.}
\label{fig-s2}
\end{figure*}

We consider a disc-shaped gate of radius $a$ in the surface plane and electrons at a depth $z$ below the surface. The gate is held at a voltage $V_d$ relative to the rest of the plane. If surface states pin the potential of the entire surface, as in the equipotential model of Ref.~\cite{Davies1995}, the potential in the half-space below follows from the Poisson integral
\begin{equation}
\phi(\mathbf{x},z)=\frac{z}{2\pi}\int\frac{V(\mathbf{x}')\,d^2x'}{\left(|\mathbf{x}-\mathbf{x}'|^2+z^2\right)^{3/2}}.
\label{eq-s-poisson}
\end{equation}
On the axis of the disc this gives $\phi(0,z)=V_d\,[1-z/(a^2+z^2)^{1/2}]$, and differentiation with respect to $z$ gives $\partial_z^2\phi=3V_d\,a^2z/(a^2+z^2)^{5/2}$. Laplace's equation with rotational symmetry then determines the in-plane curvature on the axis, $\partial_x^2\phi=\partial_y^2\phi=-\frac12\partial_z^2\phi$. The potential energy $-e\phi$ of an electron is therefore harmonic near the axis, with the spring constant
\begin{equation}
k=\frac{3}{2}\,\frac{eV_d\,a^2z}{(a^2+z^2)^{5/2}},\qquad \hbar\omega=\hbar\sqrt{k/m^*}.
\label{eq-s-k}
\end{equation}
At fixed depth $k$ is largest when $d/da\,[a^2/(a^2+z^2)^{5/2}]=0$, which gives $a^2=\frac23z^2$. Inserting this value yields $k_{\max}=(3/5)^{5/2}eV_d/z^2$ and Eq.~\eqref{eq-hwmax}. Figure~\ref{fig-s2}(a) shows $\hbar\omega_{\max}$ as a function of depth for three gate voltages. For $V_d=0.5$~V it is 7.9~meV at 30~nm and 4.7~meV at 50~nm, and for $V_d=0.25$ and 1~V at 50~nm it is 3.3 and 6.7~meV. Figure~\ref{fig-s2}(b) shows that the optimum in $a/z$ is broad, so that the gate radius need not match the optimal value exactly. The model neglects the dielectric layers, the neighbouring gates and the electrons of other dots. It assumes a pinned surface. A surface charge that stays frozen when the gate voltage changes gives a different potential, and the two descriptions can differ substantially~\cite{Davies1995}. Its purpose is to establish the scaling $\hbar\omega\propto\sqrt{V_d}/z$ and the appropriate size of a plunger gate.

\section{Initialization kinetics}
\label{sm-prep}

\subsection{Rate equations}

We describe the loading dot by the population $P_S$ of the singlet and by the total populations $P_T$ of the three triplet states and $P_D$ of the two doublet states. In our convention the doublet contains one electron more than the two-electron states. The same equations hold for a doublet with one electron less after the exchange of $f$ and $1-f$. The singlet and triplet transition energies are $\varepsilon_S=0$ and $\varepsilon_T=-\EST$, and the electrochemical potential of the reservoir is $\mu$. With $f_X=1/[1+e^{(\varepsilon_X-\mu)/\kT}]$ the transition rates are
\begin{equation}
\begin{aligned}
k_{S\to D}&=g_D\Gamma f_S, & k_{D\to S}&=g_S\Gamma(1-f_S),\\
k_{T\to D}&=g_D\Gamma f_T, & k_{D\to T}&=g_T\Gamma(1-f_T),
\end{aligned}
\label{eq-s-rates}
\end{equation}
with $g_S=1$, $g_T=3$ and $g_D=2$. Each allowed transition is assigned the same rate $\Gamma$ per final state. In equilibrium $P_D/P_S=2e^{(\mu-\varepsilon_S)/\kT}$ and $P_D/P_T=\frac23e^{(\mu-\varepsilon_T)/\kT}$, so that $P_T/P_S=3e^{-\EST/\kT}$ for every value of $\mu$. This yields Eq.~\eqref{eq-eq}.

Inside the loading window defined by $-\EST<\mu<0$, a triplet gains an electron quickly because $f_T$ is close to 1. The singlet is stable because $f_S$ is small. The doublet decays predominantly into the singlet. Every initial state is thus converted into the singlet, apart from thermal corrections.

\subsection{Protocol}

The dot starts in the mixed state $P_S=1/4$, $P_T=3/4$. The reservoir electrochemical potential is held at $\mu=-\delta w$ for $t_{\rm dwell}=2$~\us. It is then ramped linearly within a time $t_r$ to $\mu_{\rm end}=-\EST-m$ and held there for $40/\Gamma$. The margin is $m=\max(12\,\kT,0.3~{\rm meV})$. At the end point both Fermi factors vanish. The singlet and the triplet are then frozen, and any remaining doublet population decays into the singlet and the triplet in proportion to their degeneracies $g_S=1$ and $g_T=3$. We integrate the master equation exactly with matrix exponentials over 400 steps of the ramp, with $\Gamma=5\times10^{7}~{\rm s}^{-1}$. The final error is $P_T/(P_S+P_T)$.

\subsection{The fast-exit limit}

If the ramp is much faster than $1/\Gamma$, the populations at the dwell point are frozen. There the doublet population relative to the singlet is $2e^{-\delta w/\kT}$, and the triplet population is close to its equilibrium value. At the end point the doublet decays into the triplet with probability $g_T/(g_S+g_T)=3/4$, which gives Eq.~\eqref{eq-fast}. The prefactor depends on the microscopic branching ratio. Suppose that the electron that leaves the doublet can originate from the ground orbital or from an excited orbital with rates $\Gamma_g$ and $\Gamma_e$. A simple model then gives a triplet fraction of $\frac34\cdot2\Gamma_g/(2\Gamma_g+\Gamma_e)$, which can differ from 3/4 by a factor of order unity.

\subsection{The slow-exit law}

During a slow ramp the reservoir electrochemical potential changes as $\mu(t)=-\delta w-vt$. Inside the window the source of doublet population is $k_{S\to D}P_S\approx2\Gamma e^{\mu/\kT}P_S$, which decreases as $e^{-st}$ with $s=v/\kT$. The doublet decays at the rate $k_{D\to S}+k_{D\to T}\approx\Gamma$. Its population therefore obeys
\begin{equation}
\frac{dP_D}{dt}=-\Gamma\left[P_D-P_D^{\rm eq}(t)\right],\qquad P_D^{\rm eq}(t)\propto e^{-st}.
\label{eq-s-lag}
\end{equation}
The ansatz $P_D=c\,P_D^{\rm eq}$ gives $-sc=-\Gamma(c-1)$, so that $c=1/(1-s/\Gamma)=1/(1-v/\Gamma\kT)$. For a constant decay rate this solution is reached after a few tunnelling times and is exact for any $s<\Gamma$. Inside the window the triplet exchanges electrons with the doublet at a rate close to $2\Gamma$, so that it follows the doublet and acquires the same factor. The final error is therefore $\epsilon_{\rm eq}/(1-v/\Gamma\kT)$, which is Eq.~\eqref{eq-slow}. The decay rate is not constant near the triplet edge of the window, so the law is approximate. For the three cases of \figref{fig-prep}(d) it agrees with the full model to within 0.1\% for $v/\Gamma\kT\le0.3$ and to within 2\% at $v/\Gamma\kT=0.5$, while at $v/\Gamma\kT=0.7$ the deviation reaches 17\% for 1.1~meV at 1.5~K. For $v>\Gamma\kT$ the doublet population can no longer follow its equilibrium value, and the error approaches the fast-exit limit.

\subsection{Heralding}
\label{sm-herald}

A heralding readout accepts a true singlet with probability $1-b$ and accepts a triplet with probability $a$. By Bayes' rule the triplet fraction among the accepted loads is given by Eq.~\eqref{eq-herald}. The acceptance probability is $(1-\epsilon_I)(1-b)+\epsilon_Ia$, and the mean number of attempts is its inverse. For the 1.5~meV design at 1.5~K the error decreases from $2.7\times10^{-5}$ to $7.6\times10^{-9}$ with 1.0003 attempts on average. For the 1.1~meV design the error decreases from $6.0\times10^{-4}$ to $1.8\times10^{-7}$ with 1.0009 attempts. Inverting Eq.~\eqref{eq-herald} for a target $\epsilon_H$ gives $\epsilon_I\approx\epsilon_H/a$, and Eq.~\eqref{eq-eq} then gives the required splitting. For $\epsilon_H=10^{-6}$ and $a=10^{-3}$ the required splitting is $\kT\ln(3\times10^3)\approx8.0\,\kT$, which is 1.04~meV at 1.5~K.

\section{Readout model}
\label{sm-readout}

\subsection{Spin-to-charge contrast}

We treat each spin branch of the double dot as a two-level charge system in thermal equilibrium. In the singlet branch the doubly occupied charge state is lower in energy for $\varepsilon>0$, and in the triplet branch only for $\varepsilon>\EST$. The probabilities of double occupation are thus $p_S=f(-\varepsilon/\kT)$ and $p_T=f[(\EST-\varepsilon)/\kT]$. Their difference is largest at $\varepsilon=\EST/2$, where $p_S-p_T=f(-y)-f(y)=\tanh(y/2)$ with $y=\EST/2\kT$. This is Eq.~\eqref{eq-contrast}. Close to full contrast the approximation $1-\tanh(x)\approx2e^{-2x}$ holds. A contrast of $1-\epsilon_c$ then requires $\EST\approx2\kT\ln(2/\epsilon_c)$, which is $7.8\,\kT$ for $\epsilon_c=0.04$. This description assumes that the tunnel coupling between the two dots is small compared with $\kT$ and that each branch thermalizes quickly among its charge states.

\subsection{Sensor signal}

The sensor is described as a level at energy $\epsilon_0$ with a Lorentzian transmission of full width $\gamma$, coupled equally to two leads at $\pm V/2$. The Landauer current is
\begin{equation}
\begin{split}
I={}&\frac{e}{h}\int dE\,\frac{(\gamma/2)^2}{(E-\epsilon_0)^2+(\gamma/2)^2}\\
&\times\left[f\!\left(\frac{E-V/2}{\kT}\right)-f\!\left(\frac{E+V/2}{\kT}\right)\right].
\end{split}
\label{eq-s-landauer}
\end{equation}
For $V\gg\gamma,\kT$ and $\epsilon_0$ inside the bias window, the integral gives $I_{\max}=e\gamma/4\hbar$. For $\gamma\ll\kT$ the current near one edge of the bias window follows a Fermi function of $\epsilon_0$. A shift $\delta\mu$ of the level then changes the current by at most $I_{\max}[f(-\delta\mu/2\kT)-f(\delta\mu/2\kT)]=I_{\max}\tanh(\delta\mu/4\kT)$, which is Eq.~\eqref{eq-sensor}. In the full model we choose the bias $V\le V_{\max}$ and the level position that maximize $\Delta I/\sqrt{S_I}$ at each temperature. Figure~\ref{fig-s3}(a) shows the current of the present sensor as a function of the level position at four temperatures.

\subsection{Noise and assignment error}

The current noise is given by Eq.~\eqref{eq-noise}. After integration over a time $t_m$, the variance of the mean current in branch $X$ is
\begin{equation}
\sigma_X^2=\frac{S_I}{2t_m}+\Delta I^2\,p_X(1-p_X)\,\frac{2\tau_c}{t_m},
\label{eq-s-var}
\end{equation}
where the second term describes thermal switching of the readout charge with correlation time $\tau_c=5$~ns. The separation of the two mean signals is $d=(p_S-p_T)\Delta I$. With the decision threshold at the midpoint, the overlap error is $\frac14\sum_X{\rm erfc}(d/2\sqrt2\,\sigma_X)$. Relaxation of the blocked triplet during the measurement adds $t_m/4T_1$ with $1/T_1=1/T_{1,0}+\Gamma_{TS}\,p_T$, where $T_{1,0}=1$~ms and $\Gamma_{TS}=10^5~{\rm s}^{-1}$. The second term arises because a triplet that is thermally excited into the doubly occupied charge state can relax to the singlet. The factor 1/4 arises because only one of the two branches decays, and only a decay in the first half of the integration window changes the assignment. We add a floor of $2\times10^{-4}$. The total error is minimized over 121 integration times between 0.3 and 100~\us\ and over 25 readout detunings between $0.2\,\EST$ and $0.8\,\EST$.

\subsection{Sensor parameters}

\begin{figure*}[t]
\centering
\includegraphics[width=\textwidth]{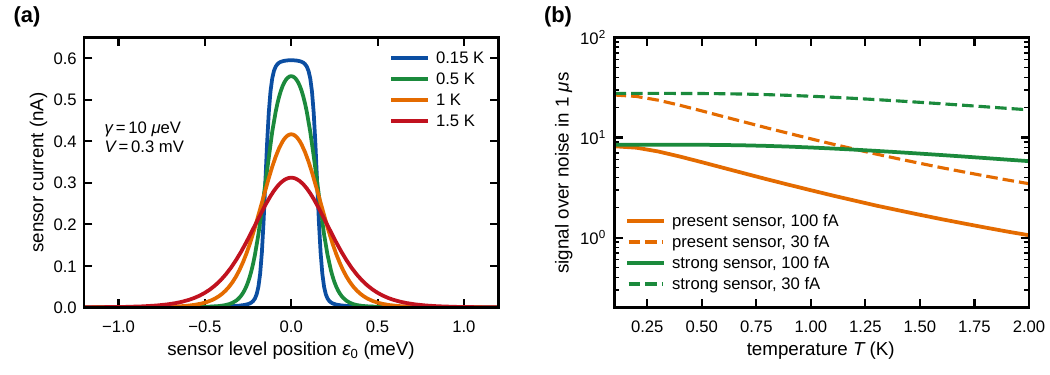}
\caption{Sensor model. (a) Current of the present sensor as a function of the level position at four temperatures, for $\gamma=10$~\ueV\ and $V=0.3$~mV. (b) Signal-to-noise ratio in 1~\us\ at the optimal operating point as a function of temperature, for the present and the strongly coupled sensor with an amplifier noise of 100 or 30~fA$/\sqrt{\rm Hz}$.}
\label{fig-s3}
\end{figure*}

All sensors have $\gamma=10$~\ueV\ and $F=0.5$. The present sensor has $\delta\mu=0.15$~meV, $V_{\max}=0.3$~mV and an amplifier noise of 100~fA$/\sqrt{\rm Hz}$. The strongly coupled sensor has $\delta\mu=0.6$~meV and $V_{\max}=1$~mV with the same amplifier. The design sensor combines the strong coupling with an amplifier noise of 30~fA$/\sqrt{\rm Hz}$. Figure~\ref{fig-s3}(b) shows the signal-to-noise ratio in 1~\us\ for the present and the strongly coupled sensor with both amplifiers. A level shift of 0.6~meV with a capacitive coupling ratio of about 0.2 requires a sensor charging energy of about 3~meV.

\section{Gate errors}
\label{sm-gates}

\subsection{From the exchange quality factor to pulse errors}

Under quasi-static Gaussian noise of width $\sigma_J$, exchange oscillations $\cos(2\pi Jt/h)$ decay with the envelope $\exp[-\frac12(2\pi\sigma_Jt/h)^2]$. This envelope reaches $1/e$ at $t_e=\sqrt2\,h/(2\pi\sigma_J)$. The number of oscillations within this time is $\Nosc=Jt_e/h$, which gives the first relation of Eq.~\eqref{eq-nosc}. A pulse designed to rotate the qubit by an angle $\theta$ instead rotates it by $\theta(1+\delta J/J)$. For a single-qubit rotation error $\delta\theta$ the average gate infidelity is $\delta\theta^2/6$, so that a $\pi$ pulse has the error $\epsilon_\pi=\pi^2\langle(\delta J/J)^2\rangle/6=1/(12\Nosc^2)$.

\subsection{Charge noise in a CNOT gate}

HRL's CNOT gate consists of 37 exchange pulses~\cite{HRLQPU2026}. If each pulse rotates by a typical angle of $\pi/2$ and the errors of different pulses are independent, the CNOT error is $37\,(\pi\sigma_J/2J)^2/6=1.7\times10^{-6}$ for $\Nosc=674$. Quasi-static noise is correlated over the duration of the gate, so that the errors can also add coherently. If they add coherently within five groups of seven pulses, the error becomes $5\,(7\pi\sigma_J/2J)^2/6=1.1\times10^{-5}$. As a conservative estimate of the charge-noise error at 150~mK we adopt $10^{-5}$, which is close to the upper value.

\subsection{Temperature dependence of charge noise}

In the model of Dutta and Horn the noise power produced by thermally activated two-level defects is $S(\omega,T)\propto(\kT/\omega)\,D(\tilde E)$~\cite{DuttaHorn1981,Connors2019}. Here $D$ is the distribution of activation energies and $\tilde E=\kT\ln(1/\omega\tau_0)$ is the activation energy of the defects that fluctuate at the angular frequency $\omega$. Paladino et~al.\ review this model and its consequences for qubits~\cite{Paladino2014}. A distribution that is approximately flat over the relevant energy range gives $S\propto T$ and thus $\beta=1$. A distribution that increases with energy gives a steeper temperature dependence. Connors et~al.\ found that the noise power at 1~Hz in Si/SiGe increases on average approximately linearly with temperature between 50~mK and 1~K, with large variations from dot to dot~\cite{Connors2019}. Petit et~al.\ measured a noise amplitude at 1~Hz that rises linearly from about 2 to about 12~\ueV$/\sqrt{\rm Hz}$ between 0.1 and 4~K in a $^{28}$Si MOS device and attribute its low-temperature offset to electrical noise~\cite{Petit2018}. If the temperature-dependent part of the amplitude is proportional to $T$, the noise power grows as $T^2$ and $\beta=2$. The fitted line itself with its offset gives an amplitude ratio of only 2.6 between 0.15 and 1.5~K. This is a power ratio of about 7 and thus milder than $\beta=1$. Our central case $\beta=1$ extrapolates the data of Connors et~al.\ beyond 1~K, and the pessimistic case $\beta=2$ extrapolates the interpretation of Petit et~al. Since $\Nosc\propto1/\sigma_J$ and $\sigma_J^2\propto S$, Eq.~\eqref{eq-beta} follows. Our model treats the noise as quasi-static during a gate. Noise components at higher frequencies would add incoherent errors that are not included here.

\subsection{Thermal excitation of the dots}

Each dot has a valley excitation at $\Ev$ and two orbital excitations near $\Eorb$. With Boltzmann weights relative to the ground state, the probability that the dot is excited is given by Eq.~\eqref{eq-n}. During an exchange pulse two electrons interact. If either of them is excited, the exchange energy differs from its calibrated value. We assume that this causes an error in the pulse with probability $\eta$. Summing over the $N_p$ pulses of a gate gives Eq.~\eqref{eq-heat}. For small $n$ the requirement $\epsilon_{\rm heat}\le\epsilon$ becomes $g\,e^{-E_{\min}/\kT}\le\epsilon/2\eta N_p$, where $E_{\min}$ is the lowest excitation energy and $g$ is the number of states close to it. This is Eq.~\eqref{eq-emin}. For $\epsilon=10^{-4}$, $\eta=0.3$ and $N_p=37$ it gives $12.31\,\kT$ for $g=1$ and $13.41\,\kT$ for $g=3$. Per exchange pulse the design dots give an error of $7.7\times10^{-7}$ at 1.5~K. We assume that an excited state relaxes quickly compared with the time between gates, so that each pulse samples the thermal population independently.

\subsection{Electron exchange with the reservoirs}

An electron in a qubit dot can tunnel to a reservoir and a reservoir electron can tunnel into a dot if the corresponding transition energy lies within a few $\kT$ of the reservoir electrochemical potential. For an energy margin $\Delta$ the thermal probability per attempt is about $e^{-\Delta/\kT}$. A margin of 2~meV gives $1.9\times10^{-7}$ at 1.5~K, which corresponds to $15.5\,\kT$. Since the tunnel couplings to the reservoirs are switched off during gates in a well-designed device, this probability applies at most once per operation.

\section{Phonons and spin at zero magnetic field}
\label{sm-phonons}

Here we summarize why phonons do not act directly on the spin of an idle exchange-only qubit at zero magnetic field. A single electron is a Kramers doublet. The electron-phonon interaction is even under time reversal and thus has no matrix elements between the two Kramers partners at first order. Khaetskii and Nazarov showed that the one-phonon spin-flip matrix element is proportional to the Zeeman energy~\cite{Khaetskii2001}. Spin-orbit coupling mixes spin and orbital motion. Golovach, Khaetskii and Loss showed that to first order in this coupling the effective field acting on the spin is $\delta\mathbf{B}(t)\propto\mathbf{B}\times\bm{\Omega}(t)$ with $\bm\Omega$ linear in the phonon field~\cite{Golovach2004}. This field vanishes at $\mathbf{B}=0$.

San-Jose et~al.\ showed that at zero magnetic field a spin can nevertheless dephase at second order through a geometric phase, provided that the fluctuating electric field moves the electron along two independent directions~\cite{SanJose2006}. In GaAs dots below about 0.1~K they found the mechanism to be driven mainly by Ohmic charge fluctuations from electron-hole excitations in nearby gates and point contacts and not by phonons, with a possible contribution of $1/f$ noise. The rate grows roughly as $T^5$ for Ohmic noise and as $T^9$ for phonons, and it scales as the inverse fourth power of the spin-orbit length $\lambda_{\rm so}$. For GaAs dots with $\lambda_{\rm so}=1$~\textmu m and an orbital energy of about 1~meV their estimate gives dephasing times of the order of seconds at 0.1~K~\cite{SanJose2006}. To estimate the effect in silicon at 1.5~K we take a dephasing time of 1~s as the reference at 0.1~K and scale it with $T^{-5}$ and with $\lambda_{\rm so}^4$. A Rashba coefficient $\alpha$ of order $10^{-12}$~eV\,cm in Si/SiGe quantum wells~\cite{Wilamowski2002} corresponds to $\lambda_{\rm so}=\hbar^2/m^*\alpha$ of several tens of micrometres, about 40~\textmu m for $\alpha=10^{-12}$~eV\,cm. For $\lambda_{\rm so}=10$, 20 and 36~\textmu m the scaled dephasing time at 1.5~K is 13~ms, 0.21~s and 2.2~s. These times are far longer than the hyperfine-limited $T_2^*$ of 19.3~\us. The larger orbital energies of a seed dot reduce the displacement that a given field produces and lengthen these times further. The phonon contribution grows faster with temperature. We have not estimated it for silicon, which lacks the piezoelectric coupling of GaAs. Experiment E5 tests directly whether idle coherence at $J=0$ depends on temperature. In our analysis the mechanism is included in the charge noise.

When exchange is active, the singlet and the triplet of a pair of electrons have different charge distributions~\cite{Hu2011,Gamble2012}. Phonons and charge fluctuations then couple to the exchange energy and to the admixture of doubly occupied charge configurations. This coupling produces relaxation and dephasing that increase with temperature~\cite{Hu2011,Kornich2014,Kornich2018}, and in calculations for Si/SiGe double dots at finite magnetic field Kornich et~al.\ found two-phonon rates that grow approximately as $T^4$ between 0.5 and 1~K~\cite{Kornich2018}. For triple dots this physics was treated at finite magnetic field in a Davies master equation~\cite{MehlDiVincenzo2013}. For Si/SiGe exchange gates Brooks et~al.\ found that phonon coupling to an excited orbital state dominates above about 0.3~K in calculations for a singlet-triplet double dot up to about 0.8~K~\cite{Brooks2024}, so its use at 1.5~K is an extrapolation. All of these processes are mediated by the charge degrees of freedom. In our model they enter through the measured exchange noise and through the thermal population of excited states.

\section{Leakage-protected idle point}
\label{sm-lpi}

In the subspace of total spin 1/2 with fixed projection $m$ each operator $\mathbf{S}_i\cdot\mathbf{S}_j$ equals $\frac14-P_{ij}$, where $P_{ij}$ projects onto the singlet of the pair $ij$. Within this two-dimensional subspace each $P_{ij}$ is a projector of rank one of the form $P_{ij}=\frac12(1+\mathbf{n}_{ij}\cdot\bm\sigma)$. The three unit vectors $\mathbf{n}_{12}$, $\mathbf{n}_{23}$ and $\mathbf{n}_{13}$ lie in one plane at angles of 120 degrees to each other. The exchange Hamiltonian in this subspace is therefore
\begin{equation}
H=-\frac14\sum_{i<j}J_{ij}-\frac12\Big(\sum_{i<j}J_{ij}\mathbf{n}_{ij}\Big)\cdot\bm\sigma.
\label{eq-s-lpi}
\end{equation}
The splitting between the two doublets equals the length of the vector $\sum J_{ij}\mathbf{n}_{ij}$. Since $\mathbf{n}_{ij}\cdot\mathbf{n}_{kl}=-\frac12$ for different pairs, its square is $\sum J_{ij}^2-\sum J_{ij}J_{kl}$. This gives Eq.~\eqref{eq-lpi} after the replacement $J\to\delta J$. For equal exchange energies $J$ on all three sides the splitting vanishes. In the quadruplet $\mathbf{S}_i\cdot\mathbf{S}_j=\frac14$ for all pairs, so that the quadruplet lies $\frac12\sum J_{ij}=3J/2$ above the centre of the doublets. This is the protecting gap $E_g$. Fluctuations $\delta J_{ij}$ with variance $\sigma_J^2$ and pair correlation $\rho$ give $\langle\Delta^2\rangle=3\sigma_J^2-3\rho\sigma_J^2$. We define $\tilde T_2^*=\sqrt2\,\hbar/\Delta_{\rm rms}$, which is the convention commonly used for quasi-static Gaussian noise. With $J=2E_g/3$ and $\sigma_J/J$ from Eq.~\eqref{eq-nosc}, this gives $\tilde T_2^*\propto\Nosc/E_g$. For $\rho=0$ and $E_g/h=5$~MHz we obtain 117~\us\ at 150~mK. For $\beta=1$ and 2 we obtain 45 and 18~\us\ at 1~K and 37 and 12~\us\ at 1.5~K. The gap at which $\tilde T_2^*$ equals 19.3~\us\ is 30.2~MHz at 150~mK. It is 11.7 and 4.5~MHz at 1~K and 9.6 and 3.0~MHz at 1.5~K for the same two values of $\beta$. Correlated fluctuations ($\rho>0$) lengthen these times. Broz et~al.\ measured a weaker dependence on the gap, roughly $E_g^{-0.4}$ at large gaps with a plateau between about 1 and 15~MHz~\cite{Broz2026LPI}. Our values are therefore upper bounds at small gaps, where the hyperfine coupling that the model omits takes over.

\section{Cryogenic power model}
\label{sm-cryo}

The Carnot work required to remove one watt of heat at a temperature $T$ and to reject it at 300~K is $(300-T)/T$. Large helium plants approach a fraction $f$ of about 0.3 of the Carnot efficiency at 4.2~K~\cite{Parma2014}, which corresponds to about 235 watts per watt for a rejection temperature of 300~K. Ref.~\cite{Parma2014} also gives an overall efficiency of 0.0028 at 4.2~K, or about 360 watts per watt, which corresponds to $f\approx0.2$. At 1.8~K the fraction is about 0.15, which corresponds to about 1~kW per watt~\cite{Parma2014}. We use $f(4.2~{\rm K})=0.25$ between these two values and $f(1.8~{\rm K})=0.15$. For a dilution refrigerator with a cooling power of 1~mW at 0.1~K~\cite{HRLQPU2026} we take an electrical input power of 40~kW. That refrigerator is precooled by three pulse-tube cryocoolers~\cite{HRLQPU2026}, and the compressor of each draws 12.0~kW at 50~Hz or 13.0~kW at 60~Hz~\cite{Hao2022}. The three compressors thus draw 36 to 39~kW before pumps and water chillers are added, so our value lies at the low end of the plausible range. It gives $f(0.1~{\rm K})=7.5\times10^{-5}$. Martin et~al.\ assume a dilution refrigerator at 15\% of the Carnot efficiency~\cite{Martin2022}. Such a refrigerator would need $2.0\times10^4$ watts per watt or about 20~W per milliwatt at 0.1~K, which is two thousand times less than our estimate. The saving per watt from 0.1 to 1.5~K would then be a factor of 9.3 relative to our value at 1.5~K and of 15 relative to 15\% of the Carnot efficiency at 1.5~K. For $10^6$ qubits with $q=1.1$~\textmu W and $p_c=1$~mW this idealized refrigerator gives $P_A=0.30$~MW against $P_B=0.28$~MW. The sensitivity analysis of \figref{fig-power}(d) covers both a tenfold improvement on our estimate and this idealized case. Between these reference points we interpolate $f\propto T^{A}$, with $A=0.603$ between 1.8 and 4.2~K and $A=2.630$ between 0.1 and 1.8~K. A commercial pulse-tube cryocooler provides 2.7~W at 4.2~K for a compressor input power of 12.0~kW at 50~Hz or 13.0~kW at 60~Hz, which corresponds to 4444 to 4815 watts per watt~\cite{Hao2022}. Small 4~K cryocoolers reach about 1 to 2\% of the Carnot efficiency, compared with up to about 30\% for large plants~\cite{Radebaugh2009,terBrake2002}. The cryocooler of Ref.~\cite{Hao2022} has a specific power about 16 times our large-plant value at 4.2~K. A system with a million qubits would use large plants, and our model assumes their efficiency for all architectures.

The power of architecture B is dominated by the controller term $Np_c\,{\rm SP}(4.2~{\rm K})$, which amounts to 0.28~MW for $10^6$ qubits and $p_c=1$~mW. The qubit term $Nq\,{\rm SP}(1.5~{\rm K})$ contributes only 2.4~kW. Even a 1.5~K stage that is ten times less efficient would increase this term to only 24~kW. The power of architecture A is dominated by the qubit term $Nq\,{\rm SP}(0.1~{\rm K})=44$~MW. The ratio of the powers of A and B therefore depends mainly on $q$, on $p_c$ and on the efficiency of the dilution refrigerator. This motivates the sensitivity analysis of \figref{fig-power}(d).

\section{Effect of an additional error on a surface code}
\label{sm-code}

Below threshold the logical error per round of a distance-$d$ surface code scales as $p_L\approx A\,(p/p_{\rm th})^{(d+1)/2}$~\cite{Fowler2012}. Replacing $p$ by $p+\delta p$ multiplies $p_L$ by $(1+\delta p/p)^{(d+1)/2}$, which is Eq.~\eqref{eq-penalty}. To restore the original $p_L$ the distance must be increased to $d'$ with $(p+\delta p)^{(d'+1)/2}p_{\rm th}^{-(d'+1)/2}=p^{(d+1)/2}p_{\rm th}^{-(d+1)/2}$, which gives the relation stated in Sec.~\ref{sec-model-code}. For $p=10^{-3}$, $p_{\rm th}=10^{-2}$ and $d=15$ an additional error of $1.184\times10^{-4}$ ($\beta=1$ at 1.5~K) gives a factor of 2.45 and $d'=15.8$. An additional error of $1.018\times10^{-3}$ ($\beta=2$ at 1.5~K) gives a factor of 275 and $d'=22.0$. At 1~K the corresponding factors are 1.55 and 17.9. The threshold $p_{\rm th}=0.57$\% fitted in Ref.~\cite{Fowler2012} leaves these factors unchanged and gives $d'=16.1$ and 25.8 at 1.5~K.

%

\end{document}